\documentclass[aps,prd,reprint,superscriptaddress,amsmath,amssymb,nofootinbib]{revtex4-2}
\usepackage{graphicx}
\usepackage[caption=false]{subfig}
\usepackage{slashed}
\usepackage{booktabs}
\usepackage[colorlinks,citecolor=blue,urlcolor=blue,linkcolor=blue]{hyperref}
\usepackage{placeins}
\usepackage{orcidlink}

\begin{document}

\title{Axion-Like Particle Coupling to the Top Quark at the Future $e^{-}p$ Collider}

\author{Karabo Mosala\orcidlink{0000-0003-3033-328X}}
\email{karabo.mosala@cern.ch}
\affiliation{School of Physics and Institute for Collider Particle Physics,
University of the Witwatersrand, Johannesburg, Wits 2050, South Africa}

\author{Katlego Machethe\orcidlink{0000-0001-6980-0952}}
\email{kmi.machethe@gmail.com}
\affiliation{School of Physics and Institute for Collider Particle Physics,
University of the Witwatersrand, Johannesburg, Wits 2050, South Africa}
\affiliation{iThemba LABS, National Research Foundation, Somerset West, South Africa}

\author{Mukesh Kumar\orcidlink{0000-0003-3681-1588}}
\email{mukesh.kumar@cern.ch}
\affiliation{School of Physics and Institute for Collider Particle Physics,
University of the Witwatersrand, Johannesburg, Wits 2050, South Africa}

\begin{abstract}
We investigate the sensitivity of the proposed Large Hadron Electron Collider to the coupling of an axion-like particle (ALP) to the top quark through the charged-current process $e^-p\to\nu_e\bar t a$, followed by the prompt decay $a\to\gamma\gamma$. The ALP is radiated from the antitop line, and the analysis considers both hadronic and leptonic antitop decays for ALP masses between $20$ and $100~\mathrm{GeV}$. We use a binned Poisson likelihood with one azimuthal-angle observable per channel to constrain the magnitude of the effective ALP--top coupling, $|g_{t\bar t}|/f_a$, as a function of the ALP mass. At $\sqrt{s}\simeq1.3~\mathrm{TeV}$, for an integrated luminosity of $1~\mathrm{ab}^{-1}$, an electron-beam polarisation of $-80\%$, and a unit diphoton branching fraction, the combined analysis yields asymptotic median expected $95\%$ confidence-level upper limits ranging from $0.45$ to $0.66~\mathrm{TeV}^{-1}$ in the simulated background setup. As a cross-check, we also report Gaussian $\chi^2$ limits based on the total selected yields and on the binned distributions of azimuthal separations and antitop decay helicity angles. The antitop-associated diphoton channel provides a complementary probe of the ALP--top interaction alongside existing searches at the Large Hadron Collider.
\end{abstract}

\maketitle

\section{Introduction}
\label{sec:intro}
Axion-like particles (ALPs) are pseudoscalars that are singlets under the Standard Model (SM) gauge group and can arise as pseudo-Nambu--Goldstone bosons of spontaneously broken approximate global symmetries. The QCD axion was originally motivated by the Peccei--Quinn solution to the strong CP problem~\cite{Peccei:1977hh, Peccei:1977ur, Weinberg:1977ma, Wilczek:1977pj}. Related pseudoscalars appear in composite models~\cite{Kim:1984pt, Redi:2016esr}, grand unified theories~\cite{Georgi:1981pu, Rubakov:1997vp, DiLuzio:2018gqe}, extra-dimensional models~\cite{Dienes:1999gw, Choi:2003wr}, supersymmetric models~\cite{Lillard:2017cwx}, and string theory~\cite{Svrcek:2006yi}. In an effective field theory (EFT) description, their masses and couplings to SM particles are independent parameters, which leads to a rich phenomenology over a wide mass range, from sub-eV to TeV scales.

ALPs with masses in the GeV--TeV range are of particular interest at high-energy colliders. Their couplings to SM gauge bosons and fermions have been studied extensively at the Large Hadron Collider (LHC) through gauge-boson fusion, diboson production and production in association with top quarks~\cite{Brivio:2017ije,Bauer:2017ris,Bauer:2018uxu,Gavela:2019cmq,Alonso-Alvarez:2018irt,Bonilla:2021ufe,Bauer:2020jbp,Bauer:2021mvw,Biekotter:2023mpd}, and constraints on the ALP--photon coupling have been derived from LEP, Tevatron and LHC searches, including photon fusion, light-by-light scattering and non-resonant diboson production~\cite{Jaeckel:2012yz,Mariotti:2017vtv,CMS:2018erd,ATLAS:2020hii,Carra:2021ycg,Craig:2018kne}.

The top quark plays a special role in ALP phenomenology. For comparable derivative Wilson coefficients, the equivalent on-shell pseudoscalar Yukawa coupling is proportional to the fermion mass, making the top quark particularly sensitive to ALP interactions. The ALP--top coupling also contributes to ALP interactions with gluons and electroweak gauge bosons through top-quark loops~\cite{Blasi:2023}. At the LHC, the ALP--top coupling has been constrained through $t\bar{t}$ production with missing transverse momentum~\cite{Esser:2023fdo}, single-top $tW$ and $t\bar{t}$ production~\cite{Hosseini:2024kuh}, and through virtual ALP effects in $t\bar{t}$ and four-top production~\cite{Blasi:2023,Phan:2023,Butterworth:2025}. Prospects for probing it at future hadron colliders have been studied in Ref.~\cite{Hosseini:2022tac}. The resulting constraints depend on the EFT benchmark and are discussed in Sec.~\ref{sec:comparison}.

Future electron--proton colliders provide a complementary environment for such searches. The Large Hadron Electron Collider (LHeC) configuration considered here collides a 60~GeV electron beam from an energy recovery linac with the 7~TeV LHC proton beam, giving a centre-of-mass energy of $\sqrt{s} \approx 1.3$~TeV and an integrated luminosity of up to $1~\text{ab}^{-1}$~\cite{LHeCStudyGroup:2012zhm,LHeCStudyGroup:2012wne}. The clean $e^-p$ environment allows the ALP--top interaction to be probed through charged-current single-antitop production. The potential of the LHeC to probe ALP couplings to gauge bosons has been demonstrated in Ref.~\cite{Mosala:2023sse}.

\begin{figure}[t]
\centering
\includegraphics[width=.45\textwidth]{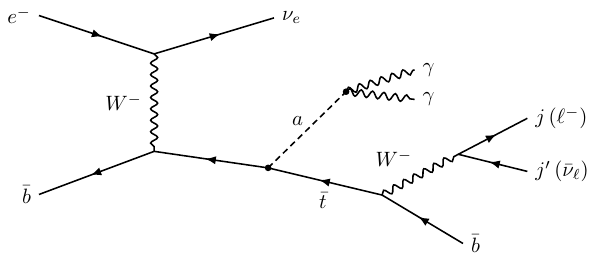}
\caption{Representative leading-order diagram for $e^-\bar b\to\nu_e\bar t a$, followed by $a\to\gamma\gamma$. The $W^-$ from the antitop decay decays hadronically ($jj$) or leptonically ($\ell^-\bar\nu_\ell$). \label{fig:feyn}}
\end{figure}

In this work, we study charged-current production of an ALP, $a$, in association with a single antitop quark at the LHeC. We work in the five-flavour scheme, in which the incoming $\bar b$ parton is described by the proton parton distribution functions. The underlying single-antitop subprocess is $e^-\bar b\to\nu_e\bar t$. Radiation of the ALP from the antitop line gives the $2\to3$ signal subprocess $e^-\bar b\to\nu_e\bar t a$, illustrated in Fig.~\ref{fig:feyn}. We consider $a\to\gamma\gamma$ and both hadronic ($\bar t\to\bar b jj$) and leptonic ($\bar t\to\bar b\,\ell^-\bar\nu_\ell$) antitop decays. The signal and background simulations include parton showering and a fast simulation of the LHeC detector. Azimuthal separations and antitop decay angles are used to estimate the expected sensitivity to the ALP--top coupling for ALP masses between 20 and 100~GeV. The projected reach is compared with benchmark-dependent constraints from the LHC.

\section{Framework}
\label{sec:frame}
\subsection{Effective Interactions and Signal Benchmark}
\label{sec:model}

We consider an effective field theory in which the ALP is a CP-odd singlet under the SM gauge group. The leading interactions of the ALP with SM fields are described by dimension-five operators with coefficients proportional to $1/f_a$, where $f_a$ is the ALP decay constant~\cite{Brivio:2017ije,Bauer:2017ris}. After
electroweak symmetry breaking, the terms relevant to our reference
benchmark are
\begin{equation}
  \mathcal{L}_{\rm eff} \supset
  \frac{g_{t\bar t}}{2f_a}\,(\partial^\mu a)\,
  \bar t\gamma_\mu\gamma_5 t
  + e^2\frac{c_{\gamma\gamma}}{f_a}\,
  a F_{\mu\nu}\tilde F^{\mu\nu},
  \label{eq:Leff}
\end{equation}
where $F_{\mu\nu}=\partial_\mu A_\nu-\partial_\nu A_\mu$ is the electromagnetic field-strength tensor of the photon field $A_\mu$, $\tilde F^{\mu\nu}=\tfrac12\epsilon^{\mu\nu\rho\sigma}F_{\rho\sigma}$ is its dual, and $e$ is the electromagnetic coupling. The dimensionless coefficients $g_{t\bar t}$ and $c_{\gamma\gamma}$ parametrise the ALP--top and ALP--photon interactions, respectively. We add the interactions in Eq.~\eqref{eq:Leff} to the SM Lagrangian in \textsc{FeynRules}~\cite{Alloul:2013bka} and use the resulting model for event generation.

The derivative ALP--top interaction is invariant under the constant shift $a\to a+\mathrm{const}$. In the signal amplitude, the internal antitop propagator at the ALP emission vertex carries the combined momentum of the outgoing antitop and ALP and is therefore off shell. The signal simulation uses the derivative vertex in Eq.~\eqref{eq:Leff}.\footnote{At tree level, between on-shell top-quark states, the derivative interaction is equivalent to the pseudoscalar Yukawa term $-i(g_{t\bar t}m_t/f_a)\,a\,\bar t\gamma_5t$. Replacing only the derivative vertex by this term in the signal amplitude can change the production rate.}

In the reference benchmark, the ALP--top interaction mediates associated antitop production, and the ALP--photon interaction induces the decay $a\to\gamma\gamma$. The remaining explicit ALP--gauge-boson coefficients ($c_{GG},c_{WW},c_{ZZ},c_{Z\gamma}$) and the direct ALP couplings to fermions other than the top quark are set to zero in the broken-phase parametrisation. The reference signal samples use $g_{t\bar t}=c_{\gamma\gamma}=1$ and $f_a=1~\mathrm{TeV}$.

The tree-level diphoton partial width in the normalisation of Eq.~\eqref{eq:Leff} is
\begin{equation}
  \Gamma(a\to\gamma\gamma)
  = \frac{e^4 c_{\gamma\gamma}^2 m_a^3}{4\pi f_a^2}
  = \frac{4\pi\alpha^2 c_{\gamma\gamma}^2 m_a^3}{f_a^2},
  \label{eq:width}
\end{equation}
where $\alpha=e^2/(4\pi)$. For the reference signal, we assume
$\mathcal{B}(a\to\gamma\gamma)=1$. At $m_a=10~\mathrm{GeV}$, the reference parameters give $\Gamma(a\to\gamma\gamma)\simeq 7\times10^{-7}~\mathrm{GeV}$ and a proper decay length of approximately $3\times10^{-10}~\mathrm{m}$. Since the width increases as $m_a^3$ at fixed coupling, the ALP is treated as prompt throughout the mass range considered.

For top-mediated production with a prompt, narrow ALP and fixed acceptance and template shapes, the selected signal yield at a given ALP mass is
\begin{equation}
  N_{\mathrm{sig}}
  = N_{\mathrm{sig}}^{\mathrm{ref}}
  \left(\frac{|g_{t\bar t}|/f_a}{1~\mathrm{TeV}^{-1}}\right)^2
  \mathcal{B}(a\to\gamma\gamma),
  \label{eq:signal-rescaling}
\end{equation}
where $N_{\mathrm{sig}}^{\mathrm{ref}}$ is the selected yield for the reference sample with unit diphoton branching fraction. The projected upper limit on $|g_{t\bar t}|/f_a$ therefore scales as $\mathcal{B}(a\to\gamma\gamma)^{-1/2}$ when only the diphoton
branching fraction is varied.

\subsection{Gaussian \texorpdfstring{$\chi^2$}{chi-squared} statistic}
\label{sec:chi2}

For a fixed ALP mass and diphoton branching fraction, we define the dimensionless signal strength
\begin{equation}
  \mu =
  \left(\frac{|g_{t\bar t}|/f_a}{g_{\mathrm{ref}}}\right)^2,
  \label{eq:poisson_signal_strength}
\end{equation}
where $g_{\mathrm{ref}}$ is the reference value of $|g_{t\bar t}|/f_a$ used to normalise the signal templates. Let $S_k$ and $B_k$ denote the reference signal and SM background yields in bin $k$, respectively. The expected yield is $N_k(\mu)=\mu S_k+B_k$. In the Gaussian approximation with background-only statistical variance $B_k$, the expected separation from the SM prediction is
\begin{equation}
  \chi^2(\mu)
  = \sum_{k:B_k>0}\frac{[N_k(\mu)-B_k]^2}{B_k}
  = \mu^2\sum_{k:B_k>0}\frac{S_k^2}{B_k}.
  \label{eq:chi2}
\end{equation}
Writing $S_k=\mathcal{L}_{\mathrm{int}}s_k$ and $B_k=\mathcal{L}_{\mathrm{int}}b_k$, where $\mathcal{L}_{\mathrm{int}}$ is the integrated luminosity and $s_k$ and $b_k$ are the selected cross sections in bin $k$, gives
\begin{equation}
  \chi^2(\mu)
  = \mu^2\mathcal{L}_{\mathrm{int}}
    \sum_{k:b_k>0}\frac{s_k^2}{b_k}.
  \label{eq:chi2scaling}
\end{equation}
At a fixed $\chi^2$ threshold, the coupling reach therefore scales as $\mathcal{L}_{\mathrm{int}}^{-1/4}$ in this background-dominated, statistical-only approximation.

\subsection{Binned Poisson likelihood and channel combination}
\label{sec:poisson_combination}

For mutually exclusive hadronic and leptonic categories $c\in\{\mathrm{had},\mathrm{lep}\}$, the combined binned likelihood is
\begin{equation}
  \mathcal{L}(\mu)=\prod_c\prod_i \mathrm{Pois}\!\left(n_{ci}\,\middle|\,\mu S_{ci}+B_{ci}\right),
  \label{eq:combined_poisson_likelihood}
\end{equation}
where $n_{ci}$ is the event count in bin $i$ of category $c$. The signal and background templates are denoted by $S_{ci}$ and $B_{ci}$.

Each event contributes to one bin in one category. The bins may describe a single observable or a joint distribution of several observables within a category. A rate-only likelihood is obtained by summing over the bins within each category and retaining one event count per category.

An upper limit $\mu_{\mathrm{up}}$ on the signal strength translates into the coupling limit
\begin{equation}
  \left(\frac{|g_{t\bar t}|}{f_a}\right)_{\mathrm{up}}
  = g_{\mathrm{ref}}\sqrt{\mu_{\mathrm{up}}}.
  \label{eq:poisson_coupling_limit}
\end{equation}

\section{Analysis and Results}
\label{sec:analysis}

\subsection{Signal and background simulation}
\label{sec:production}
Signal and background events are generated at leading order with \textsc{MadGraph5\_aMC@NLO}~\cite{Alwall:2014hca}, with $b$ quarks included in the proton through five-flavour NNPDF2.3 LO parton distributions~\cite{Ball:2012cx}, for the LHeC configuration of Sec.~\ref{sec:intro} with an electron polarisation $P_{e} = -80\%$, which, in the massless-electron limit, enhances the charged-current rates by $1-P_{e} = 1.8$. Signal samples cover $20\leq m_a\leq100~\mathrm{GeV}$ for the reference parameters of Sec.~\ref{sec:model}, $g_{\mathrm{ref}}=1~\mathrm{TeV}^{-1}$. The decays $\bar{t} \to\bar{b} jj$ and $\bar{t} \to\bar{b}\ell^{-}\bar\nu_{\ell}$ ($\ell=e,\mu$) and $a\to\gamma\gamma$ are included at matrix-element level in the narrow-width approximation, retaining spin correlations. No generator-level cuts are applied to the ALP decay photons.

\begin{figure}[t]
  \centering
  \includegraphics[width=\columnwidth]{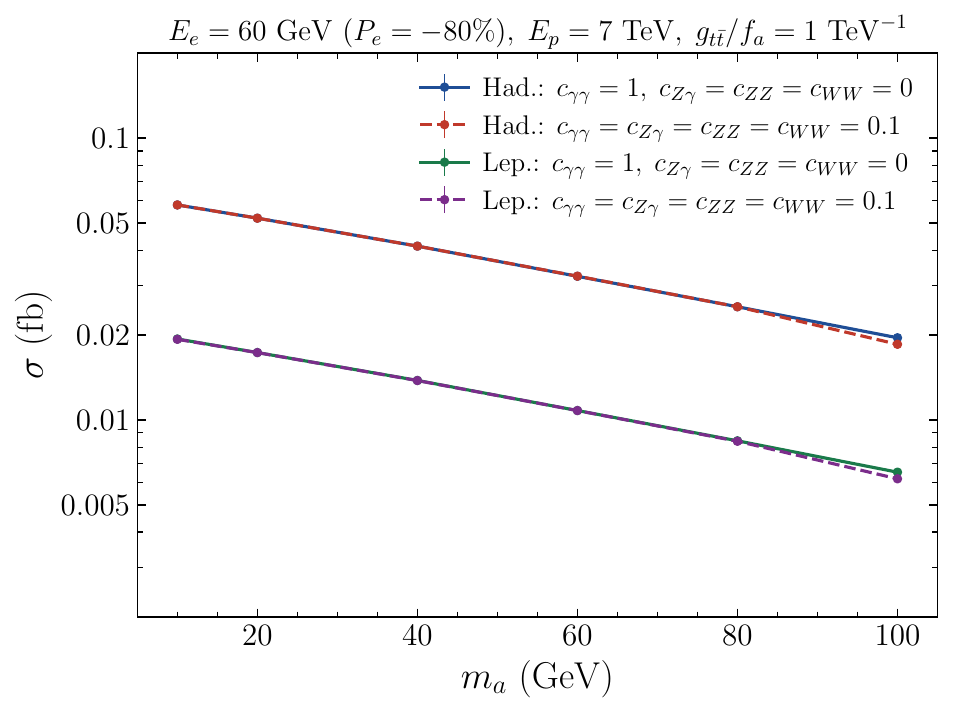}
  \caption{Signal cross sections before any selection in the hadronic and leptonic channels for $g_{t\bar t}/f_a=1~\mathrm{TeV}^{-1}$ and $P_e=-80\%$. The solid curves use $c_{\gamma\gamma}=1$, $c_{Z\gamma}=c_{ZZ}=c_{WW}=0$. The dashed curves use $c_{\gamma\gamma}=c_{Z\gamma}=c_{ZZ}=c_{WW}=0.1$.}
  \label{fig:xsec}
\end{figure}
Figure~\ref{fig:xsec} shows the signal cross sections before selection. The hadronic cross section falls from $5.2\times10^{-2}$~fb at $m_a=20$~GeV to $2.0\times10^{-2}$~fb at 100~GeV, and the leptonic cross section is approximately one third as large, as expected from the $W$ branching fractions. At $1~\mathrm{ab}^{-1}$ this gives approximately 20--53 hadronic and 7--18 leptonic events.\footnote{As a check of the signal implementation, we replace only the derivative ALP--top vertex of Eq.~\eqref{eq:Leff} by its on-shell pseudoscalar Yukawa form. Relative to the derivative benchmark, the production cross section changes by $+3\%$, $-9\%$, and $-24\%$ at the validation masses $m_a=10$, $50$, and $100~\mathrm{GeV}$, respectively. The $10~\mathrm{GeV}$ point is outside the sensitivity scan.}

The two benchmarks give nearly identical diphoton rates below the on-shell $Z\gamma$ threshold. At $m_a=100~\mathrm{GeV}$, the alternative benchmark gives $\mathcal{B}(a\to\gamma\gamma)=0.947$ when the tree-level $\gamma\gamma$ and $Z\gamma$ widths are included. The simulated ratio of diphoton signal cross sections between the alternative and reference benchmarks is $0.948$, consistent with the opening of the $Z\gamma$ decay channel accounting for the observed reduction at this mass. The sensitivity projections use the reference benchmark.

The irreducible background is $e^-p\to\bar{b} W^-\nu_{e} \gamma\gamma$ with $W^{-} \to jj$ or $\ell^{-} \bar{\nu}_{\ell}$, including all leading-order SM contributions. It is dominated by single-antitop production with two radiated photons and has no diphoton resonance. Its photons are generated with $p_T(\gamma)>10~\mathrm{GeV}$, $|\eta(\gamma)|<2.5$, $\Delta R(\gamma,\gamma)>0.4$ and $\Delta R(\gamma,j)>0.4$. Fake photons, mistagged jets from other processes and photoproduction are not included.  The generator-level photon acceptance restricts the phase space covered by the background sample, in particular at forward pseudorapidity.

\subsection{Object reconstruction and event selection}
\label{sec:selection}

Parton showering and hadronisation are performed with \textsc{Pythia8}~\cite{Bierlich:2022pfr}, and the detector response is simulated with \textsc{Delphes}~\cite{deFavereau:2013fsa} using an LHeC detector card~\cite{Ahmadova:2025vzd}. The card implements photon and lepton isolation within $\Delta R=0.4$ and a $b$-tagging efficiency of $75\%$. Jets are clustered using the anti-$k_t$ algorithm with $R=0.4$~\cite{Cacciari:2008gp}.

Events must contain at least two isolated photons. The leading ($\gamma_1$) and subleading ($\gamma_2$) photons must satisfy $p_T(\gamma_1)>40~\mathrm{GeV}$ and $p_T(\gamma_2)>20~\mathrm{GeV}$. Both must satisfy $0.5<\eta<5$, with positive $\eta$ along the proton-beam direction. At least one $b$-tagged jet is required, and the leading tagged jet, $j_b$, is assigned to the antitop candidate. In the hadronic channel, the two leading non-$b$-tagged jets, $j_1$ and $j_2$, are assigned to the $W^-$ decay, giving $p_{\bar t}=p_{j_b}+p_{j_1}+p_{j_2}$.

In the leptonic channel, the leading isolated negatively charged electron or muon is denoted by $\ell^-$. The transverse momentum of the $W$-decay antineutrino candidate is estimated as $\alpha\vec p_T^{\,\mathrm{miss}}$, with $\alpha$ scanned from $0$ to $1.5$ in steps of $0.01$. Its longitudinal momentum is inferred by imposing $m(\ell^-\bar\nu_\ell)=m_W$. When the solutions are complex, their common real part is used. The solution that minimises $|m(j_b\ell^-\bar\nu_\ell)-m_t|$, with $m_t=172.5~\mathrm{GeV}$, defines the antitop candidate. For each ALP mass hypothesis, the signal region is defined by $|m_{\gamma\gamma}-m_a|<3~\mathrm{GeV}$.

For the channel combination, hadronic events containing an isolated electron or muon with negative reconstructed charge are vetoed to make the two categories mutually exclusive. Applying both selections to all simulated samples shows that migration between the antitop decay modes would increase the hadronic and leptonic yields by approximately $5\%$ and $20\%$, respectively. In this check, omitting migration weakens the projected combined limits by approximately $4\%$.

Table~\ref{tab:cutflow} shows the cut flow for $m_a=80~\mathrm{GeV}$. At this benchmark, applying the photon pseudorapidity requirement after the transverse-momentum cuts increases $S/B$ from $0.77$ to $1.26$ in the hadronic channel and from $0.71$ to $1.15$ in the leptonic channel. Of the $5\times10^4$ simulated events per sample, approximately $1.7\times10^4$ signal events and $145$ background events pass the full hadronic selection, while approximately $1.6\times10^4$ signal events and $138$ background events pass the full leptonic selection. The cut flows for all five benchmark masses ($m_a=20$, $40$, $60$, $80$, and $100~\mathrm{GeV}$) are provided in Table~\ref{tab:cutflow_all} of the Supplemental Material.

\begin{table}[t]\centering\small
\begin{tabular}{l|rr|rr}
\hline
 & \multicolumn{2}{c}{Hadronic} & \multicolumn{2}{c}{Leptonic} \\
Selection & $S$ & $B$ & $S$ & $B$ \\
\hline
Generated & 25.4 & 202 & 8.46 & 67.5 \\
$p_T(\gamma_1)>40$~GeV & 15.7 & 34.0 & 4.74 & 10.9 \\
$p_T(\gamma_2)>20$~GeV & 10.8 & 14.1 & 3.36 & 4.70 \\
$0.5<\eta(\gamma_{1,2})<5$& 9.36 & 7.40 & 2.90 & 2.53 \\
$|m_{\gamma\gamma}-m_a|<3$~GeV & 8.71 & 0.59 & 2.70 & 0.19 \\
\hline
$S/\sqrt{B}$ (diagnostic) & \multicolumn{2}{c}{11.36} & \multicolumn{2}{c}{6.26} \\
\hline
\end{tabular}
\caption{Cut flow for an ALP mass of $m_a=80~\mathrm{GeV}$, showing the expected signal ($S$) and background ($B$) yields at an integrated luminosity of $\mathcal{L}_{\mathrm{int}}=1~\mathrm{ab}^{-1}$. The photon selection criteria are applied sequentially in the order shown. The object requirements are described in the text. The final row reports $S/\sqrt{B}$ as a diagnostic.}
\label{tab:cutflow}
\end{table}

\subsection{Angular observables}
\label{sec:observables}

We use signed azimuthal separations between reconstructed objects and helicity angles of the antitop decay products to distinguish the ALP signal from the SM background. The binned distributions are used to derive expected upper limits on $|g_{t\bar t}|/f_a$ as a function of the assumed ALP mass $m_a$. For objects $X$ and $Y$, the signed azimuthal separation is defined as $\Delta\phi(X,Y)=\phi_X-\phi_Y$, wrapped into $[-\pi,\pi]$. The helicity angle $\theta_f^*$ is the angle between the momentum of the decay product $f$ in the antitop rest frame and the antitop flight direction in the laboratory frame. At leading order and before detector selection, its normalised distribution is
\begin{equation}
  \frac{1}{\sigma}\frac{d\sigma}{d\cos\theta_f^*}
  = \frac12\left(1+\alpha_f P_{\bar t}\cos\theta_f^*\right),
  \label{eq:helicity}
\end{equation}
where $P_{\bar t}$ is the antitop polarisation along the helicity axis and $\alpha_f$ is the spin analysing power. For the antitop decay, $\alpha_{\ell^-}=-1$ and $\alpha_{\bar b}\simeq+0.39$~\cite{Brandenburg:2002xr}. At detector level, we use $\cos\theta_{j_b}^*$ in the hadronic channel and $\cos\theta_\ell^*$ in the leptonic channel.

The signal and background distributions of the angular observables
used in the analysis are shown at preselection in the Supplemental Material. In these plots, $\bar b$ denotes the reconstructed $b$-tagged jet candidate $j_b$.

\subsection{Statistical implementation}
\label{sec:statistical_implementation}

For each ALP mass $m_a$, we use the binned signal and background yields of the angular observables defined in Sec.~\ref{sec:observables} to derive expected upper limits on $|g_{t\bar t}|/f_a$. The yields are evaluated after the full event selection, including the corresponding diphoton mass window, and normalised to an integrated luminosity of $\mathcal{L}_{\mathrm{int}}=1~\mathrm{ab}^{-1}$.

In the Gaussian analysis of Eq.~\eqref{eq:chi2}, each observable is analysed separately using 10 bins. Bins with zero expected background yield ($B_k=0$) are omitted because the Gaussian variance vanishes. The rate-only cross-check uses the total selected yield in each channel.

The binned Poisson likelihood of Eq.~\eqref{eq:combined_poisson_likelihood} uses one observable per channel throughout the mass scan: $\Delta\phi(\gamma_1,j_1)$ in the hadronic channel and $\Delta\phi(\gamma_1,j_b)$ in the leptonic channel. Adjacent bins are merged until each retained bin contains at least 10 simulated background events. Events have equal weights within each simulated sample. The predicted signal and background yields are treated as fixed, with statistical fluctuations in the event counts included through the Poisson likelihood.

We evaluate the one-sided likelihood-ratio test statistic on the background-only Asimov dataset. The asymptotic median expected $95\%$ confidence-level upper limit on the signal strength $\mu$ is obtained by solving $q_{\mu,A}\simeq3.84$ in the $CL_s$ prescription~\cite{Cowan:2010js}. For the mutually exclusive hadronic and leptonic channels, the combined statistic is $q_{\mu,A}^{\mathrm{comb}}=q_{\mu,A}^{\mathrm{had}}+q_{\mu,A}^{\mathrm{lep}}$. The corresponding rate-only combination uses one bin per channel. The upper limits on $\mu$ are converted into limits on $|g_{t\bar t}|/f_a$ using Eq.~\eqref{eq:poisson_coupling_limit}.

Given the low expected background yields in the diphoton mass window, we check the asymptotic approximation using $10^5$ Poisson pseudo-experiments at each mass, with the same binned signal and background predictions. The median expected $CL_s$ coupling limits from the pseudo-experiments are weaker by up to $12\%$ for the combination, $15\%$ for the hadronic channel, and $20\%$ for the leptonic channel. The largest differences occur at $m_a=20~\mathrm{GeV}$. The two calculations agree within $1\%$ for $60\leq m_a\leq85~\mathrm{GeV}$.

\begin{figure}[t]
  \centering
  \includegraphics[width=\columnwidth]{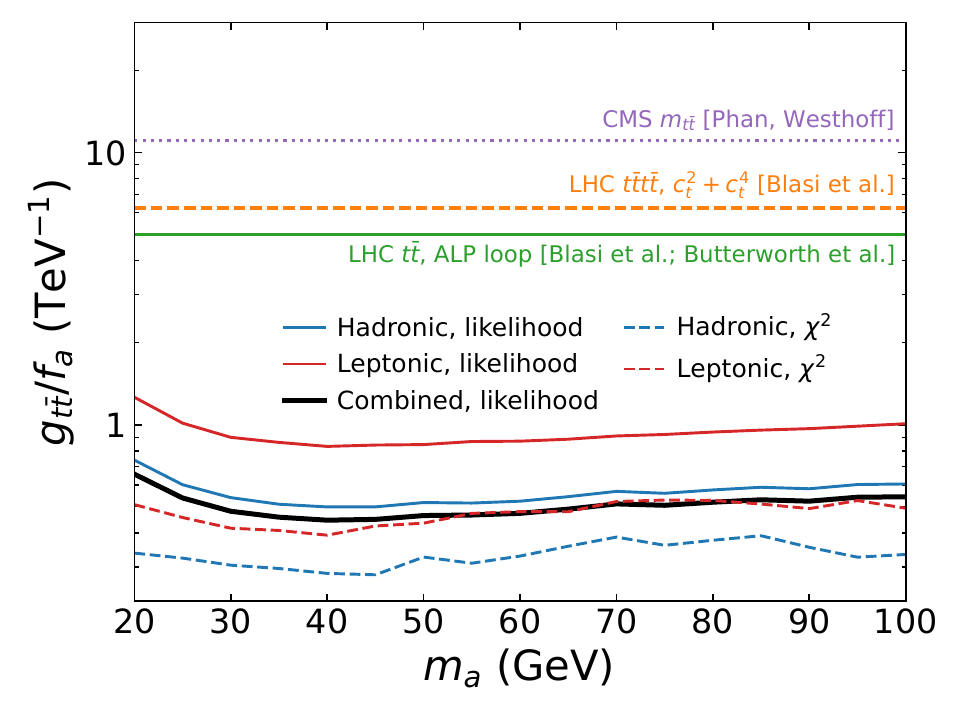}
  \caption{Median expected $95\%$ C.L.\ upper limits on $|g_{t\bar t}|/f_a$ at the LHeC for $\mathcal{L}_{\mathrm{int}}=1~\mathrm{ab}^{-1}$, $P_e=-80\%$, and $\mathcal{B}(a\to\gamma\gamma)=1$. Solid curves show the asymptotic binned Poisson limits for the hadronic and leptonic channels and their combination. Dashed curves show the strongest individual Gaussian $\chi^2$ limit at each ALP mass in each channel. Horizontal lines show benchmark-dependent LHC reference bounds from top-pair production with loop-induced ALP contributions~\cite{Blasi:2023,Butterworth:2025}, four-top production including terms quadratic and quartic in the ALP--top coupling~\cite{Blasi:2023}, and the CMS $m_{t\bar t}$ spectrum~\cite{Phan:2023}.}
  \label{fig:comparison}
\end{figure}

\subsection{Results}
\label{sec:results}

Figure~\ref{fig:comparison} shows the asymptotic median expected $95\%$ C.L.\ upper limits on $|g_{t\bar t}|/f_a$ from the binned Poisson likelihood, using one fixed angular observable per channel. Over $20\leq m_a\leq100~\mathrm{GeV}$, the limits range from $0.50$ to $0.74~\mathrm{TeV}^{-1}$ in the hadronic channel and from $0.83$ to $1.26~\mathrm{TeV}^{-1}$ in the leptonic channel. Combining the two channels gives limits of $0.45$--$0.66~\mathrm{TeV}^{-1}$. The weaker leptonic sensitivity is consistent with its signal cross section, which is approximately one third of that in the hadronic channel (Fig.~\ref{fig:xsec}).

The Gaussian cross-checks are presented in the Supplemental Material. The rate-only calculation gives upper limits of $0.32$--$0.43~\mathrm{TeV}^{-1}$ in the hadronic channel and $0.43$--$0.57~\mathrm{TeV}^{-1}$ in the leptonic channel (Fig.~\ref{fig:chi1bin}). Analysing the binned angular distributions improves on this baseline across the mass range, with best-observable limits of $0.28$--$0.39~\mathrm{TeV}^{-1}$ and $0.39$--$0.53~\mathrm{TeV}^{-1}$, respectively (Fig.~\ref{fig:chi}). The Gaussian envelope selects the strongest individual observable at each mass, while the Poisson likelihood uses one fixed observable per channel. Given the low expected background yields after the diphoton mass selection, we use the Poisson likelihood for the principal result.

\subsection{Comparison with existing bounds}
\label{sec:comparison}

Figure~\ref{fig:comparison} places the LHeC projections alongside representative LHC bounds on the ALP--top coupling. Analyses of loop-induced ALP contributions to $t\bar t$ production give a reference bound of approximately $5~\mathrm{TeV}^{-1}$~\cite{Blasi:2023,Butterworth:2025}. Four-top production gives a reference bound of $6.25~\mathrm{TeV}^{-1}$ when terms quartic in $g_{t\bar t}$ are included~\cite{Blasi:2023}, and the CMS $m_{t\bar t}$ spectrum gives a bound of $11.1~\mathrm{TeV}^{-1}$ for the benchmark with $c_{GG}=0$~\cite{Phan:2023}. The bound from $t\bar t a$ production with $a\to b\bar b$ depends on the ALP mass and reaches approximately $6.7~\mathrm{TeV}^{-1}$ near $m_a=60~\mathrm{GeV}$~\cite{Blasi:2023}. Constraints from exotic Higgs decays, $h\to Za$, are weaker in the scenarios considered in Ref.~\cite{Bauer:2017ris}.

The combined asymptotic LHeC projection is numerically lower than the representative $5~\mathrm{TeV}^{-1}$ reference bound by a factor of approximately $8$--$11$. This comparison is benchmark dependent. The LHC bounds follow from the EFT assumptions of the respective analyses, while the LHeC projection assumes prompt ALP decay with $\mathcal{B}(a\to\gamma\gamma)=1$.

Inclusive diphoton searches also constrain prompt resonances in the mass range relevant to this study. The CMS and ATLAS searches cover $10$--$70~\mathrm{GeV}$ and $66$--$110~\mathrm{GeV}$, respectively~\cite{CMS:2026zsp,ATLAS:2024bjr}. See also Ref.~\cite{Mariotti:2017vtv}. Translating these bounds into constraints on the ALP--top coupling requires specifying the production interactions, including any radiatively induced ALP--gluon amplitude. At the LHeC, the charged-current production of an ALP in association with an antitop gives complementary sensitivity to the top interaction through a reconstructed diphoton resonance.

\section{Conclusions}
\label{sec:summary}

We have investigated the sensitivity of the LHeC to the ALP--top coupling through charged-current antitop-associated production, $e^-p\to\nu_e\bar t a$, with prompt $a\to\gamma\gamma$ decays. The study considers both hadronic and leptonic antitop decays for $20\leq m_a\leq100~\mathrm{GeV}$ at $\sqrt{s}\simeq1.3~\mathrm{TeV}$, using simulated signals and SM backgrounds that include parton showering and a fast detector simulation.

For an integrated luminosity of $1~\mathrm{ab}^{-1}$, electron-beam polarisation $P_e=-80\%$, and unit diphoton branching fraction, the combined binned Poisson likelihood gives asymptotic median expected $95\%$ C.L.\ upper limits of $0.45$--$0.66~\mathrm{TeV}^{-1}$ on $|g_{t\bar t}|/f_a$. The Poisson pseudo-experiment check gives combined limits up to $12\%$ weaker than the asymptotic projection. Under the assumed signal benchmark and for the simulated background composition, the antitop-associated diphoton channel provides a complementary probe of the ALP--top interaction alongside LHC measurements of top-quark production and inclusive diphoton searches.


\bibliographystyle{apsrev4-2}
\bibliography{biblio,feynrules}

\begin{thebibliography}{48}%
\makeatletter
\providecommand \@ifxundefined [1]{%
 \@ifx{#1\undefined}
}%
\providecommand \@ifnum [1]{%
 \ifnum #1\expandafter \@firstoftwo
 \else \expandafter \@secondoftwo
 \fi
}%
\providecommand \@ifx [1]{%
 \ifx #1\expandafter \@firstoftwo
 \else \expandafter \@secondoftwo
 \fi
}%
\providecommand \natexlab [1]{#1}%
\providecommand \enquote  [1]{``#1''}%
\providecommand \bibnamefont  [1]{#1}%
\providecommand \bibfnamefont [1]{#1}%
\providecommand \citenamefont [1]{#1}%
\providecommand \href@noop [0]{\@secondoftwo}%
\providecommand \href [0]{\begingroup \@sanitize@url \@href}%
\providecommand \@href[1]{\@@startlink{#1}\@@href}%
\providecommand \@@href[1]{\endgroup#1\@@endlink}%
\providecommand \@sanitize@url [0]{\catcode `\\12\catcode `\$12\catcode
  `\&12\catcode `\#12\catcode `\^12\catcode `\_12\catcode `\%12\relax}%
\providecommand \@@startlink[1]{}%
\providecommand \@@endlink[0]{}%
\providecommand \url  [0]{\begingroup\@sanitize@url \@url }%
\providecommand \@url [1]{\endgroup\@href {#1}{\urlprefix }}%
\providecommand \urlprefix  [0]{URL }%
\providecommand \Eprint [0]{\href }%
\providecommand \doibase [0]{https://doi.org/}%
\providecommand \selectlanguage [0]{\@gobble}%
\providecommand \bibinfo  [0]{\@secondoftwo}%
\providecommand \bibfield  [0]{\@secondoftwo}%
\providecommand \translation [1]{[#1]}%
\providecommand \BibitemOpen [0]{}%
\providecommand \bibitemStop [0]{}%
\providecommand \bibitemNoStop [0]{.\EOS\space}%
\providecommand \EOS [0]{\spacefactor3000\relax}%
\providecommand \BibitemShut  [1]{\csname bibitem#1\endcsname}%
\let\auto@bib@innerbib\@empty
\bibitem [{\citenamefont {Peccei}\ and\ \citenamefont
  {Quinn}(1977{\natexlab{a}})}]{Peccei:1977hh}%
  \BibitemOpen
  \bibfield  {author} {\bibinfo {author} {\bibfnamefont {R.~D.}\ \bibnamefont
  {Peccei}}\ and\ \bibinfo {author} {\bibfnamefont {H.~R.}\ \bibnamefont
  {Quinn}},\ }\href {https://doi.org/10.1103/PhysRevLett.38.1440} {\bibfield
  {journal} {\bibinfo  {journal} {Phys. Rev. Lett.}\ }\textbf {\bibinfo
  {volume} {38}},\ \bibinfo {pages} {1440} (\bibinfo {year}
  {1977}{\natexlab{a}})}\BibitemShut {NoStop}%
\bibitem [{\citenamefont {Peccei}\ and\ \citenamefont
  {Quinn}(1977{\natexlab{b}})}]{Peccei:1977ur}%
  \BibitemOpen
  \bibfield  {author} {\bibinfo {author} {\bibfnamefont {R.~D.}\ \bibnamefont
  {Peccei}}\ and\ \bibinfo {author} {\bibfnamefont {H.~R.}\ \bibnamefont
  {Quinn}},\ }\href {https://doi.org/10.1103/PhysRevD.16.1791} {\bibfield
  {journal} {\bibinfo  {journal} {Phys. Rev. D}\ }\textbf {\bibinfo {volume}
  {16}},\ \bibinfo {pages} {1791} (\bibinfo {year}
  {1977}{\natexlab{b}})}\BibitemShut {NoStop}%
\bibitem [{\citenamefont {Weinberg}(1978)}]{Weinberg:1977ma}%
  \BibitemOpen
  \bibfield  {author} {\bibinfo {author} {\bibfnamefont {S.}~\bibnamefont
  {Weinberg}},\ }\href {https://doi.org/10.1103/PhysRevLett.40.223} {\bibfield
  {journal} {\bibinfo  {journal} {Phys. Rev. Lett.}\ }\textbf {\bibinfo
  {volume} {40}},\ \bibinfo {pages} {223} (\bibinfo {year} {1978})}\BibitemShut
  {NoStop}%
\bibitem [{\citenamefont {Wilczek}(1978)}]{Wilczek:1977pj}%
  \BibitemOpen
  \bibfield  {author} {\bibinfo {author} {\bibfnamefont {F.}~\bibnamefont
  {Wilczek}},\ }\href {https://doi.org/10.1103/PhysRevLett.40.279} {\bibfield
  {journal} {\bibinfo  {journal} {Phys. Rev. Lett.}\ }\textbf {\bibinfo
  {volume} {40}},\ \bibinfo {pages} {279} (\bibinfo {year} {1978})}\BibitemShut
  {NoStop}%
\bibitem [{\citenamefont {Kim}(1985)}]{Kim:1984pt}%
  \BibitemOpen
  \bibfield  {author} {\bibinfo {author} {\bibfnamefont {J.~E.}\ \bibnamefont
  {Kim}},\ }\href {https://doi.org/10.1103/PhysRevD.31.1733} {\bibfield
  {journal} {\bibinfo  {journal} {Phys. Rev. D}\ }\textbf {\bibinfo {volume}
  {31}},\ \bibinfo {pages} {1733} (\bibinfo {year} {1985})}\BibitemShut
  {NoStop}%
\bibitem [{\citenamefont {Redi}\ and\ \citenamefont
  {Sato}(2016)}]{Redi:2016esr}%
  \BibitemOpen
  \bibfield  {author} {\bibinfo {author} {\bibfnamefont {M.}~\bibnamefont
  {Redi}}\ and\ \bibinfo {author} {\bibfnamefont {R.}~\bibnamefont {Sato}},\
  }\href {https://doi.org/10.1007/JHEP05(2016)104} {\bibfield  {journal}
  {\bibinfo  {journal} {JHEP}\ }\textbf {\bibinfo {volume} {05}},\ \bibinfo
  {pages} {104}},\ \Eprint {https://arxiv.org/abs/1602.05427} {arXiv:1602.05427
  [hep-ph]} \BibitemShut {NoStop}%
\bibitem [{\citenamefont {Georgi}\ \emph {et~al.}(1981)\citenamefont {Georgi},
  \citenamefont {Hall},\ and\ \citenamefont {Wise}}]{Georgi:1981pu}%
  \BibitemOpen
  \bibfield  {author} {\bibinfo {author} {\bibfnamefont {H.~M.}\ \bibnamefont
  {Georgi}}, \bibinfo {author} {\bibfnamefont {L.~J.}\ \bibnamefont {Hall}},\
  and\ \bibinfo {author} {\bibfnamefont {M.~B.}\ \bibnamefont {Wise}},\ }\href
  {https://doi.org/10.1016/0550-3213(81)90433-8} {\bibfield  {journal}
  {\bibinfo  {journal} {Nucl. Phys. B}\ }\textbf {\bibinfo {volume} {192}},\
  \bibinfo {pages} {409} (\bibinfo {year} {1981})}\BibitemShut {NoStop}%
\bibitem [{\citenamefont {Rubakov}(1997)}]{Rubakov:1997vp}%
  \BibitemOpen
  \bibfield  {author} {\bibinfo {author} {\bibfnamefont {V.~A.}\ \bibnamefont
  {Rubakov}},\ }\href {https://doi.org/10.1134/1.567390} {\bibfield  {journal}
  {\bibinfo  {journal} {JETP Lett.}\ }\textbf {\bibinfo {volume} {65}},\
  \bibinfo {pages} {621} (\bibinfo {year} {1997})},\ \Eprint
  {https://arxiv.org/abs/hep-ph/9703409} {arXiv:hep-ph/9703409 [hep-ph]}
  \BibitemShut {NoStop}%
\bibitem [{\citenamefont {Luzio}\ \emph {et~al.}(2018)\citenamefont {Luzio},
  \citenamefont {Ringwald},\ and\ \citenamefont {Tamarit}}]{DiLuzio:2018gqe}%
  \BibitemOpen
  \bibfield  {author} {\bibinfo {author} {\bibfnamefont {L.~D.}\ \bibnamefont
  {Luzio}}, \bibinfo {author} {\bibfnamefont {A.}~\bibnamefont {Ringwald}},\
  and\ \bibinfo {author} {\bibfnamefont {C.}~\bibnamefont {Tamarit}},\ }\href
  {https://doi.org/10.1103/PhysRevD.98.095011} {\bibfield  {journal} {\bibinfo
  {journal} {Phys. Rev. D}\ }\textbf {\bibinfo {volume} {98}},\ \bibinfo
  {pages} {095011} (\bibinfo {year} {2018})},\ \Eprint
  {https://arxiv.org/abs/1807.09769} {arXiv:1807.09769 [hep-ph]} \BibitemShut
  {NoStop}%
\bibitem [{\citenamefont {Dienes}\ \emph {et~al.}(2000)\citenamefont {Dienes},
  \citenamefont {Dudas},\ and\ \citenamefont {Gherghetta}}]{Dienes:1999gw}%
  \BibitemOpen
  \bibfield  {author} {\bibinfo {author} {\bibfnamefont {K.~R.}\ \bibnamefont
  {Dienes}}, \bibinfo {author} {\bibfnamefont {E.}~\bibnamefont {Dudas}},\ and\
  \bibinfo {author} {\bibfnamefont {T.}~\bibnamefont {Gherghetta}},\ }\href
  {https://doi.org/10.1103/PhysRevD.62.105023} {\bibfield  {journal} {\bibinfo
  {journal} {Phys. Rev. D}\ }\textbf {\bibinfo {volume} {62}},\ \bibinfo
  {pages} {105023} (\bibinfo {year} {2000})},\ \Eprint
  {https://arxiv.org/abs/hep-ph/9912455} {arXiv:hep-ph/9912455 [hep-ph]}
  \BibitemShut {NoStop}%
\bibitem [{\citenamefont {w.~Choi}(2004)}]{Choi:2003wr}%
  \BibitemOpen
  \bibfield  {author} {\bibinfo {author} {\bibfnamefont {K.}~\bibnamefont
  {w.~Choi}},\ }\href {https://doi.org/10.1103/PhysRevLett.92.101602}
  {\bibfield  {journal} {\bibinfo  {journal} {Phys. Rev. Lett.}\ }\textbf
  {\bibinfo {volume} {92}},\ \bibinfo {pages} {101602} (\bibinfo {year}
  {2004})},\ \Eprint {https://arxiv.org/abs/hep-ph/0308024}
  {arXiv:hep-ph/0308024 [hep-ph]} \BibitemShut {NoStop}%
\bibitem [{\citenamefont {Lillard}\ and\ \citenamefont
  {Tait}(2017)}]{Lillard:2017cwx}%
  \BibitemOpen
  \bibfield  {author} {\bibinfo {author} {\bibfnamefont {B.}~\bibnamefont
  {Lillard}}\ and\ \bibinfo {author} {\bibfnamefont {T.~M.~P.}\ \bibnamefont
  {Tait}},\ }\href {https://doi.org/10.1007/JHEP11(2017)005} {\bibfield
  {journal} {\bibinfo  {journal} {JHEP}\ }\textbf {\bibinfo {volume} {11}},\
  \bibinfo {pages} {005}},\ \Eprint {https://arxiv.org/abs/1707.04261}
  {arXiv:1707.04261 [hep-ph]} \BibitemShut {NoStop}%
\bibitem [{\citenamefont {Svrcek}\ and\ \citenamefont
  {Witten}(2006)}]{Svrcek:2006yi}%
  \BibitemOpen
  \bibfield  {author} {\bibinfo {author} {\bibfnamefont {P.}~\bibnamefont
  {Svrcek}}\ and\ \bibinfo {author} {\bibfnamefont {E.}~\bibnamefont
  {Witten}},\ }\href {https://doi.org/10.1088/1126-6708/2006/06/051} {\bibfield
   {journal} {\bibinfo  {journal} {JHEP}\ }\textbf {\bibinfo {volume} {06}},\
  \bibinfo {pages} {051}},\ \Eprint {https://arxiv.org/abs/hep-th/0605206}
  {arXiv:hep-th/0605206 [hep-th]} \BibitemShut {NoStop}%
\bibitem [{\citenamefont {Brivio}\ \emph {et~al.}(2017)\citenamefont {Brivio},
  \citenamefont {Gavela}, \citenamefont {Merlo}, \citenamefont {Mimasu},
  \citenamefont {No}, \citenamefont {del Rey},\ and\ \citenamefont
  {Sanz}}]{Brivio:2017ije}%
  \BibitemOpen
  \bibfield  {author} {\bibinfo {author} {\bibfnamefont {I.}~\bibnamefont
  {Brivio}}, \bibinfo {author} {\bibfnamefont {M.~B.}\ \bibnamefont {Gavela}},
  \bibinfo {author} {\bibfnamefont {L.}~\bibnamefont {Merlo}}, \bibinfo
  {author} {\bibfnamefont {K.}~\bibnamefont {Mimasu}}, \bibinfo {author}
  {\bibfnamefont {J.~M.}\ \bibnamefont {No}}, \bibinfo {author} {\bibfnamefont
  {R.}~\bibnamefont {del Rey}},\ and\ \bibinfo {author} {\bibfnamefont
  {V.}~\bibnamefont {Sanz}},\ }\href
  {https://doi.org/10.1140/epjc/s10052-017-5111-3} {\bibfield  {journal}
  {\bibinfo  {journal} {Eur. Phys. J. C}\ }\textbf {\bibinfo {volume} {77}},\
  \bibinfo {pages} {572} (\bibinfo {year} {2017})},\ \Eprint
  {https://arxiv.org/abs/1701.05379} {arXiv:1701.05379 [hep-ph]} \BibitemShut
  {NoStop}%
\bibitem [{\citenamefont {Bauer}\ \emph {et~al.}(2017)\citenamefont {Bauer},
  \citenamefont {Neubert},\ and\ \citenamefont {Thamm}}]{Bauer:2017ris}%
  \BibitemOpen
  \bibfield  {author} {\bibinfo {author} {\bibfnamefont {M.}~\bibnamefont
  {Bauer}}, \bibinfo {author} {\bibfnamefont {M.}~\bibnamefont {Neubert}},\
  and\ \bibinfo {author} {\bibfnamefont {A.}~\bibnamefont {Thamm}},\ }\href
  {https://doi.org/10.1007/JHEP12(2017)044} {\bibfield  {journal} {\bibinfo
  {journal} {JHEP}\ }\textbf {\bibinfo {volume} {12}},\ \bibinfo {pages}
  {044}},\ \Eprint {https://arxiv.org/abs/1708.00443} {arXiv:1708.00443
  [hep-ph]} \BibitemShut {NoStop}%
\bibitem [{\citenamefont {Bauer}\ \emph {et~al.}(2019)\citenamefont {Bauer},
  \citenamefont {Heiles}, \citenamefont {Neubert},\ and\ \citenamefont
  {Thamm}}]{Bauer:2018uxu}%
  \BibitemOpen
  \bibfield  {author} {\bibinfo {author} {\bibfnamefont {M.}~\bibnamefont
  {Bauer}}, \bibinfo {author} {\bibfnamefont {M.}~\bibnamefont {Heiles}},
  \bibinfo {author} {\bibfnamefont {M.}~\bibnamefont {Neubert}},\ and\ \bibinfo
  {author} {\bibfnamefont {A.}~\bibnamefont {Thamm}},\ }\href
  {https://doi.org/10.1140/epjc/s10052-019-6587-9} {\bibfield  {journal}
  {\bibinfo  {journal} {Eur. Phys. J. C}\ }\textbf {\bibinfo {volume} {79}},\
  \bibinfo {pages} {74} (\bibinfo {year} {2019})},\ \Eprint
  {https://arxiv.org/abs/1808.10323} {arXiv:1808.10323 [hep-ph]} \BibitemShut
  {NoStop}%
\bibitem [{\citenamefont {Gavela}\ \emph {et~al.}(2020)\citenamefont {Gavela},
  \citenamefont {No}, \citenamefont {Sanz},\ and\ \citenamefont
  {de~Troc{\'o}niz}}]{Gavela:2019cmq}%
  \BibitemOpen
  \bibfield  {author} {\bibinfo {author} {\bibfnamefont {M.~B.}\ \bibnamefont
  {Gavela}}, \bibinfo {author} {\bibfnamefont {J.~M.}\ \bibnamefont {No}},
  \bibinfo {author} {\bibfnamefont {V.}~\bibnamefont {Sanz}},\ and\ \bibinfo
  {author} {\bibfnamefont {J.~F.}\ \bibnamefont {de~Troc{\'o}niz}},\ }\href
  {https://doi.org/10.1103/PhysRevLett.124.051802} {\bibfield  {journal}
  {\bibinfo  {journal} {Phys. Rev. Lett.}\ }\textbf {\bibinfo {volume} {124}},\
  \bibinfo {pages} {051802} (\bibinfo {year} {2020})},\ \Eprint
  {https://arxiv.org/abs/1905.12953} {arXiv:1905.12953 [hep-ph]} \BibitemShut
  {NoStop}%
\bibitem [{\citenamefont {Alonso-{\'A}lvarez}\ \emph
  {et~al.}(2019)\citenamefont {Alonso-{\'A}lvarez}, \citenamefont {Gavela},\
  and\ \citenamefont {Quilez}}]{Alonso-Alvarez:2018irt}%
  \BibitemOpen
  \bibfield  {author} {\bibinfo {author} {\bibfnamefont {G.}~\bibnamefont
  {Alonso-{\'A}lvarez}}, \bibinfo {author} {\bibfnamefont {M.~B.}\ \bibnamefont
  {Gavela}},\ and\ \bibinfo {author} {\bibfnamefont {P.}~\bibnamefont
  {Quilez}},\ }\href {https://doi.org/10.1140/epjc/s10052-019-6732-5}
  {\bibfield  {journal} {\bibinfo  {journal} {Eur. Phys. J. C}\ }\textbf
  {\bibinfo {volume} {79}},\ \bibinfo {pages} {223} (\bibinfo {year} {2019})},\
  \Eprint {https://arxiv.org/abs/1811.05466} {arXiv:1811.05466 [hep-ph]}
  \BibitemShut {NoStop}%
\bibitem [{\citenamefont {Bonilla}\ \emph {et~al.}(2021)\citenamefont
  {Bonilla}, \citenamefont {Brivio}, \citenamefont {Gavela},\ and\
  \citenamefont {Sanz}}]{Bonilla:2021ufe}%
  \BibitemOpen
  \bibfield  {author} {\bibinfo {author} {\bibfnamefont {J.}~\bibnamefont
  {Bonilla}}, \bibinfo {author} {\bibfnamefont {I.}~\bibnamefont {Brivio}},
  \bibinfo {author} {\bibfnamefont {M.~B.}\ \bibnamefont {Gavela}},\ and\
  \bibinfo {author} {\bibfnamefont {V.}~\bibnamefont {Sanz}},\ }\href
  {https://doi.org/10.1007/JHEP11(2021)168} {\bibfield  {journal} {\bibinfo
  {journal} {JHEP}\ }\textbf {\bibinfo {volume} {11}},\ \bibinfo {pages}
  {168}},\ \Eprint {https://arxiv.org/abs/2107.11392} {arXiv:2107.11392
  [hep-ph]} \BibitemShut {NoStop}%
\bibitem [{\citenamefont {Bauer}\ \emph {et~al.}(2021)\citenamefont {Bauer},
  \citenamefont {Neubert}, \citenamefont {Renner}, \citenamefont {Schnubel},\
  and\ \citenamefont {Thamm}}]{Bauer:2020jbp}%
  \BibitemOpen
  \bibfield  {author} {\bibinfo {author} {\bibfnamefont {M.}~\bibnamefont
  {Bauer}}, \bibinfo {author} {\bibfnamefont {M.}~\bibnamefont {Neubert}},
  \bibinfo {author} {\bibfnamefont {S.}~\bibnamefont {Renner}}, \bibinfo
  {author} {\bibfnamefont {M.}~\bibnamefont {Schnubel}},\ and\ \bibinfo
  {author} {\bibfnamefont {A.}~\bibnamefont {Thamm}},\ }\href
  {https://doi.org/10.1007/JHEP04(2021)063} {\bibfield  {journal} {\bibinfo
  {journal} {JHEP}\ }\textbf {\bibinfo {volume} {04}},\ \bibinfo {pages}
  {063}},\ \Eprint {https://arxiv.org/abs/2012.12272} {arXiv:2012.12272
  [hep-ph]} \BibitemShut {NoStop}%
\bibitem [{\citenamefont {Bauer}\ \emph {et~al.}(2022)\citenamefont {Bauer},
  \citenamefont {Neubert}, \citenamefont {Renner}, \citenamefont {Schnubel},\
  and\ \citenamefont {Thamm}}]{Bauer:2021mvw}%
  \BibitemOpen
  \bibfield  {author} {\bibinfo {author} {\bibfnamefont {M.}~\bibnamefont
  {Bauer}}, \bibinfo {author} {\bibfnamefont {M.}~\bibnamefont {Neubert}},
  \bibinfo {author} {\bibfnamefont {S.}~\bibnamefont {Renner}}, \bibinfo
  {author} {\bibfnamefont {M.}~\bibnamefont {Schnubel}},\ and\ \bibinfo
  {author} {\bibfnamefont {A.}~\bibnamefont {Thamm}},\ }\href
  {https://doi.org/10.1007/JHEP09(2022)056} {\bibfield  {journal} {\bibinfo
  {journal} {JHEP}\ }\textbf {\bibinfo {volume} {09}},\ \bibinfo {pages}
  {056}},\ \Eprint {https://arxiv.org/abs/2110.10698} {arXiv:2110.10698
  [hep-ph]} \BibitemShut {NoStop}%
\bibitem [{\citenamefont {Biek{\"o}tter}\ \emph {et~al.}(2023)\citenamefont
  {Biek{\"o}tter}, \citenamefont {Fuentes-Mart{\'\i}n}, \citenamefont {Galda},\
  and\ \citenamefont {Neubert}}]{Biekotter:2023mpd}%
  \BibitemOpen
  \bibfield  {author} {\bibinfo {author} {\bibfnamefont {A.}~\bibnamefont
  {Biek{\"o}tter}}, \bibinfo {author} {\bibfnamefont {J.}~\bibnamefont
  {Fuentes-Mart{\'\i}n}}, \bibinfo {author} {\bibfnamefont {A.~M.}\
  \bibnamefont {Galda}},\ and\ \bibinfo {author} {\bibfnamefont
  {M.}~\bibnamefont {Neubert}},\ }\href
  {https://doi.org/10.1007/JHEP09(2023)120} {\bibfield  {journal} {\bibinfo
  {journal} {JHEP}\ }\textbf {\bibinfo {volume} {09}},\ \bibinfo {pages}
  {120}},\ \Eprint {https://arxiv.org/abs/2307.10372} {arXiv:2307.10372
  [hep-ph]} \BibitemShut {NoStop}%
\bibitem [{\citenamefont {Jaeckel}\ \emph {et~al.}(2013)\citenamefont
  {Jaeckel}, \citenamefont {Jankowiak},\ and\ \citenamefont
  {Spannowsky}}]{Jaeckel:2012yz}%
  \BibitemOpen
  \bibfield  {author} {\bibinfo {author} {\bibfnamefont {J.}~\bibnamefont
  {Jaeckel}}, \bibinfo {author} {\bibfnamefont {M.}~\bibnamefont {Jankowiak}},\
  and\ \bibinfo {author} {\bibfnamefont {M.}~\bibnamefont {Spannowsky}},\
  }\href {https://doi.org/10.1016/j.dark.2013.06.001} {\bibfield  {journal}
  {\bibinfo  {journal} {Phys. Dark Univ.}\ }\textbf {\bibinfo {volume} {2}},\
  \bibinfo {pages} {111} (\bibinfo {year} {2013})},\ \Eprint
  {https://arxiv.org/abs/1212.3620} {arXiv:1212.3620 [hep-ph]} \BibitemShut
  {NoStop}%
\bibitem [{\citenamefont {Mariotti}\ \emph {et~al.}(2018)\citenamefont
  {Mariotti}, \citenamefont {Redigolo}, \citenamefont {Sala},\ and\
  \citenamefont {Tobioka}}]{Mariotti:2017vtv}%
  \BibitemOpen
  \bibfield  {author} {\bibinfo {author} {\bibfnamefont {A.}~\bibnamefont
  {Mariotti}}, \bibinfo {author} {\bibfnamefont {D.}~\bibnamefont {Redigolo}},
  \bibinfo {author} {\bibfnamefont {F.}~\bibnamefont {Sala}},\ and\ \bibinfo
  {author} {\bibfnamefont {K.}~\bibnamefont {Tobioka}},\ }\href
  {https://doi.org/10.1016/j.physletb.2018.06.039} {\bibfield  {journal}
  {\bibinfo  {journal} {Phys. Lett. B}\ }\textbf {\bibinfo {volume} {783}},\
  \bibinfo {pages} {13} (\bibinfo {year} {2018})},\ \Eprint
  {https://arxiv.org/abs/1710.01743} {arXiv:1710.01743 [hep-ph]} \BibitemShut
  {NoStop}%
\bibitem [{\citenamefont {Sirunyan}\ \emph {et~al.}(2019)\citenamefont
  {Sirunyan} \emph {et~al.}}]{CMS:2018erd}%
  \BibitemOpen
  \bibfield  {author} {\bibinfo {author} {\bibfnamefont {A.~M.}\ \bibnamefont
  {Sirunyan}} \emph {et~al.} (\bibinfo {collaboration} {CMS}),\ }\href
  {https://doi.org/10.1016/j.physletb.2019.134826} {\bibfield  {journal}
  {\bibinfo  {journal} {Phys. Lett. B}\ }\textbf {\bibinfo {volume} {797}},\
  \bibinfo {pages} {134826} (\bibinfo {year} {2019})},\ \Eprint
  {https://arxiv.org/abs/1810.04602} {arXiv:1810.04602 [hep-ex]} \BibitemShut
  {NoStop}%
\bibitem [{\citenamefont {Aad}\ \emph {et~al.}(2021)\citenamefont {Aad} \emph
  {et~al.}}]{ATLAS:2020hii}%
  \BibitemOpen
  \bibfield  {author} {\bibinfo {author} {\bibfnamefont {G.}~\bibnamefont
  {Aad}} \emph {et~al.} (\bibinfo {collaboration} {ATLAS}),\ }\href
  {https://doi.org/10.1007/JHEP03(2021)243} {\bibfield  {journal} {\bibinfo
  {journal} {JHEP}\ }\textbf {\bibinfo {volume} {03}},\ \bibinfo {pages}
  {243}},\ \bibinfo {note} {erratum: JHEP 11 (2021), 050},\ \Eprint
  {https://arxiv.org/abs/2008.05355} {arXiv:2008.05355 [hep-ex]} \BibitemShut
  {NoStop}%
\bibitem [{\citenamefont {Carra}\ \emph {et~al.}(2021)\citenamefont {Carra},
  \citenamefont {Goumarre}, \citenamefont {Gupta}, \citenamefont {Heim},
  \citenamefont {Heinemann}, \citenamefont {Kuechler}, \citenamefont {Meloni},
  \citenamefont {Quilez},\ and\ \citenamefont {Yap}}]{Carra:2021ycg}%
  \BibitemOpen
  \bibfield  {author} {\bibinfo {author} {\bibfnamefont {S.}~\bibnamefont
  {Carra}}, \bibinfo {author} {\bibfnamefont {V.}~\bibnamefont {Goumarre}},
  \bibinfo {author} {\bibfnamefont {R.}~\bibnamefont {Gupta}}, \bibinfo
  {author} {\bibfnamefont {S.}~\bibnamefont {Heim}}, \bibinfo {author}
  {\bibfnamefont {B.}~\bibnamefont {Heinemann}}, \bibinfo {author}
  {\bibfnamefont {J.}~\bibnamefont {Kuechler}}, \bibinfo {author}
  {\bibfnamefont {F.}~\bibnamefont {Meloni}}, \bibinfo {author} {\bibfnamefont
  {P.}~\bibnamefont {Quilez}},\ and\ \bibinfo {author} {\bibfnamefont {Y.~C.}\
  \bibnamefont {Yap}},\ }\href {https://doi.org/10.1103/PhysRevD.104.092005}
  {\bibfield  {journal} {\bibinfo  {journal} {Phys. Rev. D}\ }\textbf {\bibinfo
  {volume} {104}},\ \bibinfo {pages} {092005} (\bibinfo {year} {2021})},\
  \Eprint {https://arxiv.org/abs/2106.10085} {arXiv:2106.10085 [hep-ex]}
  \BibitemShut {NoStop}%
\bibitem [{\citenamefont {Craig}\ \emph {et~al.}(2018)\citenamefont {Craig},
  \citenamefont {Hook},\ and\ \citenamefont {Kasko}}]{Craig:2018kne}%
  \BibitemOpen
  \bibfield  {author} {\bibinfo {author} {\bibfnamefont {N.}~\bibnamefont
  {Craig}}, \bibinfo {author} {\bibfnamefont {A.}~\bibnamefont {Hook}},\ and\
  \bibinfo {author} {\bibfnamefont {S.}~\bibnamefont {Kasko}},\ }\href
  {https://doi.org/10.1007/JHEP09(2018)028} {\bibfield  {journal} {\bibinfo
  {journal} {JHEP}\ }\textbf {\bibinfo {volume} {09}},\ \bibinfo {pages}
  {028}},\ \Eprint {https://arxiv.org/abs/1805.06538} {arXiv:1805.06538
  [hep-ph]} \BibitemShut {NoStop}%
\bibitem [{\citenamefont {Blasi}\ \emph {et~al.}(2024)\citenamefont {Blasi},
  \citenamefont {Maltoni}, \citenamefont {Mariotti}, \citenamefont {Mimasu},
  \citenamefont {Pagani},\ and\ \citenamefont {Tentori}}]{Blasi:2023}%
  \BibitemOpen
  \bibfield  {author} {\bibinfo {author} {\bibfnamefont {S.}~\bibnamefont
  {Blasi}}, \bibinfo {author} {\bibfnamefont {F.}~\bibnamefont {Maltoni}},
  \bibinfo {author} {\bibfnamefont {A.}~\bibnamefont {Mariotti}}, \bibinfo
  {author} {\bibfnamefont {K.}~\bibnamefont {Mimasu}}, \bibinfo {author}
  {\bibfnamefont {D.}~\bibnamefont {Pagani}},\ and\ \bibinfo {author}
  {\bibfnamefont {S.}~\bibnamefont {Tentori}},\ }\href
  {https://doi.org/10.1007/JHEP06(2024)077} {\bibfield  {journal} {\bibinfo
  {journal} {JHEP}\ }\textbf {\bibinfo {volume} {06}},\ \bibinfo {pages}
  {077}},\ \Eprint {https://arxiv.org/abs/2311.16048} {arXiv:2311.16048
  [hep-ph]} \BibitemShut {NoStop}%
\bibitem [{\citenamefont {Esser}\ \emph {et~al.}(2023)\citenamefont {Esser},
  \citenamefont {Madigan}, \citenamefont {Sanz},\ and\ \citenamefont
  {Ubiali}}]{Esser:2023fdo}%
  \BibitemOpen
  \bibfield  {author} {\bibinfo {author} {\bibfnamefont {F.}~\bibnamefont
  {Esser}}, \bibinfo {author} {\bibfnamefont {M.}~\bibnamefont {Madigan}},
  \bibinfo {author} {\bibfnamefont {V.}~\bibnamefont {Sanz}},\ and\ \bibinfo
  {author} {\bibfnamefont {M.}~\bibnamefont {Ubiali}},\ }\href
  {https://doi.org/10.1007/JHEP09(2023)063} {\bibfield  {journal} {\bibinfo
  {journal} {JHEP}\ }\textbf {\bibinfo {volume} {09}},\ \bibinfo {pages}
  {063}},\ \Eprint {https://arxiv.org/abs/2303.17634} {arXiv:2303.17634
  [hep-ph]} \BibitemShut {NoStop}%
\bibitem [{\citenamefont {Hosseini}\ and\ \citenamefont
  {Najafabadi}(2024)}]{Hosseini:2024kuh}%
  \BibitemOpen
  \bibfield  {author} {\bibinfo {author} {\bibfnamefont {Y.}~\bibnamefont
  {Hosseini}}\ and\ \bibinfo {author} {\bibfnamefont {M.~M.}\ \bibnamefont
  {Najafabadi}},\ }\href {https://doi.org/10.1103/PhysRevD.110.055026}
  {\bibfield  {journal} {\bibinfo  {journal} {Phys. Rev. D}\ }\textbf {\bibinfo
  {volume} {110}},\ \bibinfo {pages} {055026} (\bibinfo {year} {2024})},\
  \Eprint {https://arxiv.org/abs/2408.11588} {arXiv:2408.11588 [hep-ph]}
  \BibitemShut {NoStop}%
\bibitem [{\citenamefont {Phan}\ and\ \citenamefont
  {Westhoff}(2024)}]{Phan:2023}%
  \BibitemOpen
  \bibfield  {author} {\bibinfo {author} {\bibfnamefont {A.~V.}\ \bibnamefont
  {Phan}}\ and\ \bibinfo {author} {\bibfnamefont {S.}~\bibnamefont
  {Westhoff}},\ }\href {https://doi.org/10.1007/JHEP05(2024)075} {\bibfield
  {journal} {\bibinfo  {journal} {JHEP}\ }\textbf {\bibinfo {volume} {05}},\
  \bibinfo {pages} {075}},\ \Eprint {https://arxiv.org/abs/2312.00872}
  {arXiv:2312.00872 [hep-ph]} \BibitemShut {NoStop}%
\bibitem [{\citenamefont {Butterworth}\ \emph {et~al.}(2026)\citenamefont
  {Butterworth}, \citenamefont {Cullingworth}, \citenamefont {Egan},
  \citenamefont {Esser}, \citenamefont {Sanz},\ and\ \citenamefont
  {Ubiali}}]{Butterworth:2025}%
  \BibitemOpen
  \bibfield  {author} {\bibinfo {author} {\bibfnamefont {J.}~\bibnamefont
  {Butterworth}}, \bibinfo {author} {\bibfnamefont {M.}~\bibnamefont
  {Cullingworth}}, \bibinfo {author} {\bibfnamefont {J.}~\bibnamefont {Egan}},
  \bibinfo {author} {\bibfnamefont {F.}~\bibnamefont {Esser}}, \bibinfo
  {author} {\bibfnamefont {V.}~\bibnamefont {Sanz}},\ and\ \bibinfo {author}
  {\bibfnamefont {M.}~\bibnamefont {Ubiali}},\ }\href
  {https://doi.org/10.1007/JHEP02(2026)073} {\bibfield  {journal} {\bibinfo
  {journal} {JHEP}\ }\textbf {\bibinfo {volume} {02}},\ \bibinfo {pages}
  {073}},\ \Eprint {https://arxiv.org/abs/2508.21660} {arXiv:2508.21660
  [hep-ph]} \BibitemShut {NoStop}%
\bibitem [{\citenamefont {Hosseini}\ and\ \citenamefont
  {Najafabadi}(2022)}]{Hosseini:2022tac}%
  \BibitemOpen
  \bibfield  {author} {\bibinfo {author} {\bibfnamefont {Y.}~\bibnamefont
  {Hosseini}}\ and\ \bibinfo {author} {\bibfnamefont {M.~M.}\ \bibnamefont
  {Najafabadi}},\ }\href {https://doi.org/10.3390/universe8060301} {\bibfield
  {journal} {\bibinfo  {journal} {Universe}\ }\textbf {\bibinfo {volume} {8}},\
  \bibinfo {pages} {301} (\bibinfo {year} {2022})},\ \Eprint
  {https://arxiv.org/abs/2208.00414} {arXiv:2208.00414 [hep-ph]} \BibitemShut
  {NoStop}%
\bibitem [{\citenamefont {Fernandez}\ \emph
  {et~al.}(2012{\natexlab{a}})\citenamefont {Fernandez} \emph
  {et~al.}}]{LHeCStudyGroup:2012zhm}%
  \BibitemOpen
  \bibfield  {author} {\bibinfo {author} {\bibfnamefont {J.~L.~A.}\
  \bibnamefont {Fernandez}} \emph {et~al.} (\bibinfo {collaboration} {LHeC
  Study Group}),\ }\href {https://doi.org/10.1088/0954-3899/39/7/075001}
  {\bibfield  {journal} {\bibinfo  {journal} {J. Phys. G}\ }\textbf {\bibinfo
  {volume} {39}},\ \bibinfo {pages} {075001} (\bibinfo {year}
  {2012}{\natexlab{a}})},\ \Eprint {https://arxiv.org/abs/1206.2913}
  {arXiv:1206.2913 [physics.acc-ph]} \BibitemShut {NoStop}%
\bibitem [{\citenamefont {Fernandez}\ \emph
  {et~al.}(2012{\natexlab{b}})\citenamefont {Fernandez} \emph
  {et~al.}}]{LHeCStudyGroup:2012wne}%
  \BibitemOpen
  \bibfield  {author} {\bibinfo {author} {\bibfnamefont {J.~L.~A.}\
  \bibnamefont {Fernandez}} \emph {et~al.} (\bibinfo {collaboration} {LHeC
  Study Group}),\ }\href@noop {} {\bibinfo {title} {On the relation of the lhec
  and the {LHC}}},\ \bibinfo {howpublished} {arXiv:1211.5102} (\bibinfo {year}
  {2012}{\natexlab{b}}),\ \Eprint {https://arxiv.org/abs/1211.5102}
  {arXiv:1211.5102 [hep-ex]} \BibitemShut {NoStop}%
\bibitem [{\citenamefont {Mosala}\ \emph {et~al.}(2024)\citenamefont {Mosala},
  \citenamefont {Sharma}, \citenamefont {Kumar},\ and\ \citenamefont
  {Goyal}}]{Mosala:2023sse}%
  \BibitemOpen
  \bibfield  {author} {\bibinfo {author} {\bibfnamefont {K.}~\bibnamefont
  {Mosala}}, \bibinfo {author} {\bibfnamefont {P.}~\bibnamefont {Sharma}},
  \bibinfo {author} {\bibfnamefont {M.}~\bibnamefont {Kumar}},\ and\ \bibinfo
  {author} {\bibfnamefont {A.}~\bibnamefont {Goyal}},\ }\href
  {https://doi.org/10.1140/epjc/s10052-024-12401-9} {\bibfield  {journal}
  {\bibinfo  {journal} {Eur. Phys. J. C}\ }\textbf {\bibinfo {volume} {84}},\
  \bibinfo {pages} {44} (\bibinfo {year} {2024})},\ \Eprint
  {https://arxiv.org/abs/2307.00394} {arXiv:2307.00394 [hep-ph]} \BibitemShut
  {NoStop}%
\bibitem [{\citenamefont {Alloul}\ \emph {et~al.}(2014)\citenamefont {Alloul},
  \citenamefont {Christensen}, \citenamefont {Degrande}, \citenamefont {Duhr},\
  and\ \citenamefont {Fuks}}]{Alloul:2013bka}%
  \BibitemOpen
  \bibfield  {author} {\bibinfo {author} {\bibfnamefont {A.}~\bibnamefont
  {Alloul}}, \bibinfo {author} {\bibfnamefont {N.~D.}\ \bibnamefont
  {Christensen}}, \bibinfo {author} {\bibfnamefont {C.}~\bibnamefont
  {Degrande}}, \bibinfo {author} {\bibfnamefont {C.}~\bibnamefont {Duhr}},\
  and\ \bibinfo {author} {\bibfnamefont {B.}~\bibnamefont {Fuks}},\ }\href
  {https://doi.org/10.1016/j.cpc.2014.04.012} {\bibfield  {journal} {\bibinfo
  {journal} {Comput. Phys. Commun.}\ }\textbf {\bibinfo {volume} {185}},\
  \bibinfo {pages} {2250} (\bibinfo {year} {2014})},\ \Eprint
  {https://arxiv.org/abs/1310.1921} {arXiv:1310.1921 [hep-ph]} \BibitemShut
  {NoStop}%
\bibitem [{\citenamefont {Alwall}\ \emph {et~al.}(2014)\citenamefont {Alwall},
  \citenamefont {Frederix}, \citenamefont {Frixione}, \citenamefont {Hirschi},
  \citenamefont {Maltoni}, \citenamefont {Mattelaer}, \citenamefont {Shao},
  \citenamefont {Stelzer}, \citenamefont {Torrielli},\ and\ \citenamefont
  {Zaro}}]{Alwall:2014hca}%
  \BibitemOpen
  \bibfield  {author} {\bibinfo {author} {\bibfnamefont {J.}~\bibnamefont
  {Alwall}}, \bibinfo {author} {\bibfnamefont {R.}~\bibnamefont {Frederix}},
  \bibinfo {author} {\bibfnamefont {S.}~\bibnamefont {Frixione}}, \bibinfo
  {author} {\bibfnamefont {V.}~\bibnamefont {Hirschi}}, \bibinfo {author}
  {\bibfnamefont {F.}~\bibnamefont {Maltoni}}, \bibinfo {author} {\bibfnamefont
  {O.}~\bibnamefont {Mattelaer}}, \bibinfo {author} {\bibfnamefont {H.~S.}\
  \bibnamefont {Shao}}, \bibinfo {author} {\bibfnamefont {T.}~\bibnamefont
  {Stelzer}}, \bibinfo {author} {\bibfnamefont {P.}~\bibnamefont {Torrielli}},\
  and\ \bibinfo {author} {\bibfnamefont {M.}~\bibnamefont {Zaro}},\ }\href
  {https://doi.org/10.1007/JHEP07(2014)079} {\bibfield  {journal} {\bibinfo
  {journal} {JHEP}\ }\textbf {\bibinfo {volume} {07}},\ \bibinfo {pages}
  {079}},\ \Eprint {https://arxiv.org/abs/1405.0301} {arXiv:1405.0301 [hep-ph]}
  \BibitemShut {NoStop}%
\bibitem [{\citenamefont {Ball}\ \emph {et~al.}(2013)\citenamefont {Ball} \emph
  {et~al.}}]{Ball:2012cx}%
  \BibitemOpen
  \bibfield  {author} {\bibinfo {author} {\bibfnamefont {R.~D.}\ \bibnamefont
  {Ball}} \emph {et~al.} (\bibinfo {collaboration} {NNPDF}),\ }\href
  {https://doi.org/10.1016/j.nuclphysb.2012.10.003} {\bibfield  {journal}
  {\bibinfo  {journal} {Nucl. Phys. B}\ }\textbf {\bibinfo {volume} {867}},\
  \bibinfo {pages} {244} (\bibinfo {year} {2013})},\ \Eprint
  {https://arxiv.org/abs/1207.1303} {arXiv:1207.1303 [hep-ph]} \BibitemShut
  {NoStop}%
\bibitem [{\citenamefont {Bierlich}\ \emph {et~al.}(2022)\citenamefont
  {Bierlich}, \citenamefont {Chakraborty}, \citenamefont {Desai}, \citenamefont
  {Gellersen}, \citenamefont {Helenius}, \citenamefont {Ilten}, \citenamefont
  {L{\"o}nnblad}, \citenamefont {Mrenna}, \citenamefont {Prestel},
  \citenamefont {Preuss} \emph {et~al.}}]{Bierlich:2022pfr}%
  \BibitemOpen
  \bibfield  {author} {\bibinfo {author} {\bibfnamefont {C.}~\bibnamefont
  {Bierlich}}, \bibinfo {author} {\bibfnamefont {S.}~\bibnamefont
  {Chakraborty}}, \bibinfo {author} {\bibfnamefont {N.}~\bibnamefont {Desai}},
  \bibinfo {author} {\bibfnamefont {L.}~\bibnamefont {Gellersen}}, \bibinfo
  {author} {\bibfnamefont {I.}~\bibnamefont {Helenius}}, \bibinfo {author}
  {\bibfnamefont {P.}~\bibnamefont {Ilten}}, \bibinfo {author} {\bibfnamefont
  {L.}~\bibnamefont {L{\"o}nnblad}}, \bibinfo {author} {\bibfnamefont
  {S.}~\bibnamefont {Mrenna}}, \bibinfo {author} {\bibfnamefont
  {S.}~\bibnamefont {Prestel}}, \bibinfo {author} {\bibfnamefont {C.~T.}\
  \bibnamefont {Preuss}}, \emph {et~al.},\ }\href
  {https://doi.org/10.21468/SciPostPhysCodeb.8} {\bibfield  {journal} {\bibinfo
   {journal} {SciPost Phys. Codeb.}\ }\textbf {\bibinfo {volume} {2022}},\
  \bibinfo {pages} {8} (\bibinfo {year} {2022})},\ \Eprint
  {https://arxiv.org/abs/2203.11601} {arXiv:2203.11601 [hep-ph]} \BibitemShut
  {NoStop}%
\bibitem [{\citenamefont {de~Favereau}\ \emph {et~al.}(2014)\citenamefont
  {de~Favereau} \emph {et~al.}}]{deFavereau:2013fsa}%
  \BibitemOpen
  \bibfield  {author} {\bibinfo {author} {\bibfnamefont {J.}~\bibnamefont
  {de~Favereau}} \emph {et~al.} (\bibinfo {collaboration} {DELPHES 3}),\ }\href
  {https://doi.org/10.1007/JHEP02(2014)057} {\bibfield  {journal} {\bibinfo
  {journal} {JHEP}\ }\textbf {\bibinfo {volume} {02}},\ \bibinfo {pages}
  {057}},\ \Eprint {https://arxiv.org/abs/1307.6346} {arXiv:1307.6346 [hep-ex]}
  \BibitemShut {NoStop}%
\bibitem [{\citenamefont {Ahmadova}\ \emph {et~al.}(2026)\citenamefont
  {Ahmadova}, \citenamefont {Andr{\'e}}, \citenamefont {Armesto}, \citenamefont
  {Azuelos}, \citenamefont {Behnke}, \citenamefont {Boonekamp}, \citenamefont
  {Bonvini}, \citenamefont {Britzger}, \citenamefont {Br{\"u}ning},
  \citenamefont {Bud} \emph {et~al.}}]{Ahmadova:2025vzd}%
  \BibitemOpen
  \bibfield  {author} {\bibinfo {author} {\bibfnamefont {F.}~\bibnamefont
  {Ahmadova}}, \bibinfo {author} {\bibfnamefont {K.}~\bibnamefont {Andr{\'e}}},
  \bibinfo {author} {\bibfnamefont {N.}~\bibnamefont {Armesto}}, \bibinfo
  {author} {\bibfnamefont {G.}~\bibnamefont {Azuelos}}, \bibinfo {author}
  {\bibfnamefont {O.}~\bibnamefont {Behnke}}, \bibinfo {author} {\bibfnamefont
  {M.}~\bibnamefont {Boonekamp}}, \bibinfo {author} {\bibfnamefont
  {M.}~\bibnamefont {Bonvini}}, \bibinfo {author} {\bibfnamefont
  {D.}~\bibnamefont {Britzger}}, \bibinfo {author} {\bibfnamefont
  {O.}~\bibnamefont {Br{\"u}ning}}, \bibinfo {author} {\bibfnamefont {T.~A.}\
  \bibnamefont {Bud}}, \emph {et~al.},\ }\href
  {https://doi.org/10.1088/1361-6471/aebca1} {\bibfield  {journal} {\bibinfo
  {journal} {J. Phys. G}\ }\textbf {\bibinfo {volume} {53}},\ \bibinfo {pages}
  {110501} (\bibinfo {year} {2026})},\ \Eprint
  {https://arxiv.org/abs/2503.17727} {arXiv:2503.17727 [hep-ex]} \BibitemShut
  {NoStop}%
\bibitem [{\citenamefont {Cacciari}\ \emph {et~al.}(2008)\citenamefont
  {Cacciari}, \citenamefont {Salam},\ and\ \citenamefont
  {Soyez}}]{Cacciari:2008gp}%
  \BibitemOpen
  \bibfield  {author} {\bibinfo {author} {\bibfnamefont {M.}~\bibnamefont
  {Cacciari}}, \bibinfo {author} {\bibfnamefont {G.~P.}\ \bibnamefont
  {Salam}},\ and\ \bibinfo {author} {\bibfnamefont {G.}~\bibnamefont {Soyez}},\
  }\href {https://doi.org/10.1088/1126-6708/2008/04/063} {\bibfield  {journal}
  {\bibinfo  {journal} {JHEP}\ }\textbf {\bibinfo {volume} {04}},\ \bibinfo
  {pages} {063}},\ \Eprint {https://arxiv.org/abs/0802.1189} {arXiv:0802.1189
  [hep-ph]} \BibitemShut {NoStop}%
\bibitem [{\citenamefont {Brandenburg}\ \emph {et~al.}(2002)\citenamefont
  {Brandenburg}, \citenamefont {Si},\ and\ \citenamefont
  {Uwer}}]{Brandenburg:2002xr}%
  \BibitemOpen
  \bibfield  {author} {\bibinfo {author} {\bibfnamefont {A.}~\bibnamefont
  {Brandenburg}}, \bibinfo {author} {\bibfnamefont {Z.~G.}\ \bibnamefont
  {Si}},\ and\ \bibinfo {author} {\bibfnamefont {P.}~\bibnamefont {Uwer}},\
  }\href {https://doi.org/10.1016/S0370-2693(02)02098-1} {\bibfield  {journal}
  {\bibinfo  {journal} {Phys. Lett. B}\ }\textbf {\bibinfo {volume} {539}},\
  \bibinfo {pages} {235} (\bibinfo {year} {2002})},\ \Eprint
  {https://arxiv.org/abs/hep-ph/0205023} {arXiv:hep-ph/0205023 [hep-ph]}
  \BibitemShut {NoStop}%
\bibitem [{\citenamefont {Cowan}\ \emph {et~al.}(2011)\citenamefont {Cowan},
  \citenamefont {Cranmer}, \citenamefont {Gross},\ and\ \citenamefont
  {Vitells}}]{Cowan:2010js}%
  \BibitemOpen
  \bibfield  {author} {\bibinfo {author} {\bibfnamefont {G.}~\bibnamefont
  {Cowan}}, \bibinfo {author} {\bibfnamefont {K.}~\bibnamefont {Cranmer}},
  \bibinfo {author} {\bibfnamefont {E.}~\bibnamefont {Gross}},\ and\ \bibinfo
  {author} {\bibfnamefont {O.}~\bibnamefont {Vitells}},\ }\href
  {https://doi.org/10.1140/epjc/s10052-011-1554-0} {\bibfield  {journal}
  {\bibinfo  {journal} {Eur. Phys. J. C}\ }\textbf {\bibinfo {volume} {71}},\
  \bibinfo {pages} {1554} (\bibinfo {year} {2011})},\ \bibinfo {note}
  {[Erratum: Eur.Phys.J.C 73, 2501 (2013)]},\ \Eprint
  {https://arxiv.org/abs/1007.1727} {arXiv:1007.1727 [physics.data-an]}
  \BibitemShut {NoStop}%
\bibitem [{\citenamefont {Hayrapetyan}\ \emph {et~al.}(2026)\citenamefont
  {Hayrapetyan} \emph {et~al.}}]{CMS:2026zsp}%
  \BibitemOpen
  \bibfield  {author} {\bibinfo {author} {\bibfnamefont {A.}~\bibnamefont
  {Hayrapetyan}} \emph {et~al.} (\bibinfo {collaboration} {CMS}),\ }\href
  {https://doi.org/10.1103/q2mh-7mhj} {\bibfield  {journal} {\bibinfo
  {journal} {Phys. Rev. D}\ }\textbf {\bibinfo {volume} {114}},\ \bibinfo
  {pages} {032005} (\bibinfo {year} {2026})},\ \Eprint
  {https://arxiv.org/abs/2603.03250} {arXiv:2603.03250 [hep-ex]} \BibitemShut
  {NoStop}%
\bibitem [{\citenamefont {Aad}\ \emph {et~al.}(2025)\citenamefont {Aad} \emph
  {et~al.}}]{ATLAS:2024bjr}%
  \BibitemOpen
  \bibfield  {author} {\bibinfo {author} {\bibfnamefont {G.}~\bibnamefont
  {Aad}} \emph {et~al.} (\bibinfo {collaboration} {ATLAS}),\ }\href
  {https://doi.org/10.1007/JHEP01(2025)053} {\bibfield  {journal} {\bibinfo
  {journal} {JHEP}\ }\textbf {\bibinfo {volume} {01}},\ \bibinfo {pages}
  {053}},\ \Eprint {https://arxiv.org/abs/2407.07546} {arXiv:2407.07546
  [hep-ex]} \BibitemShut {NoStop}%
\end{thebibliography}%

\clearpage
\onecolumngrid
\setlength{\textfloatsep}{10pt plus 3pt minus 2pt}
\setlength{\floatsep}{8pt plus 3pt minus 2pt}
\setlength{\intextsep}{9pt plus 3pt minus 2pt}
\renewcommand{\topfraction}{0.92}
\renewcommand{\bottomfraction}{0.85}
\renewcommand{\textfraction}{0.08}
\renewcommand{\floatpagefraction}{0.65}
\setcounter{topnumber}{4}
\setcounter{bottomnumber}{3}
\setcounter{totalnumber}{5}

\setcounter{figure}{0}
\setcounter{table}{0}
\renewcommand{\thefigure}{S\arabic{figure}}
\renewcommand{\thetable}{S\arabic{table}}
\providecommand{\theHfigure}{}
\providecommand{\theHtable}{}
\renewcommand{\theHfigure}{supp.\arabic{figure}}
\renewcommand{\theHtable}{supp.\arabic{table}}

\section*{Supplemental Material}
\label{sec:supp_mat}

\subsection*{Photon kinematics and selection yields}

\begin{figure}[!htbp]
  \centering
  \subfloat[\label{fig:hd_photon_pt_a1}]{\includegraphics[width=.48\textwidth]{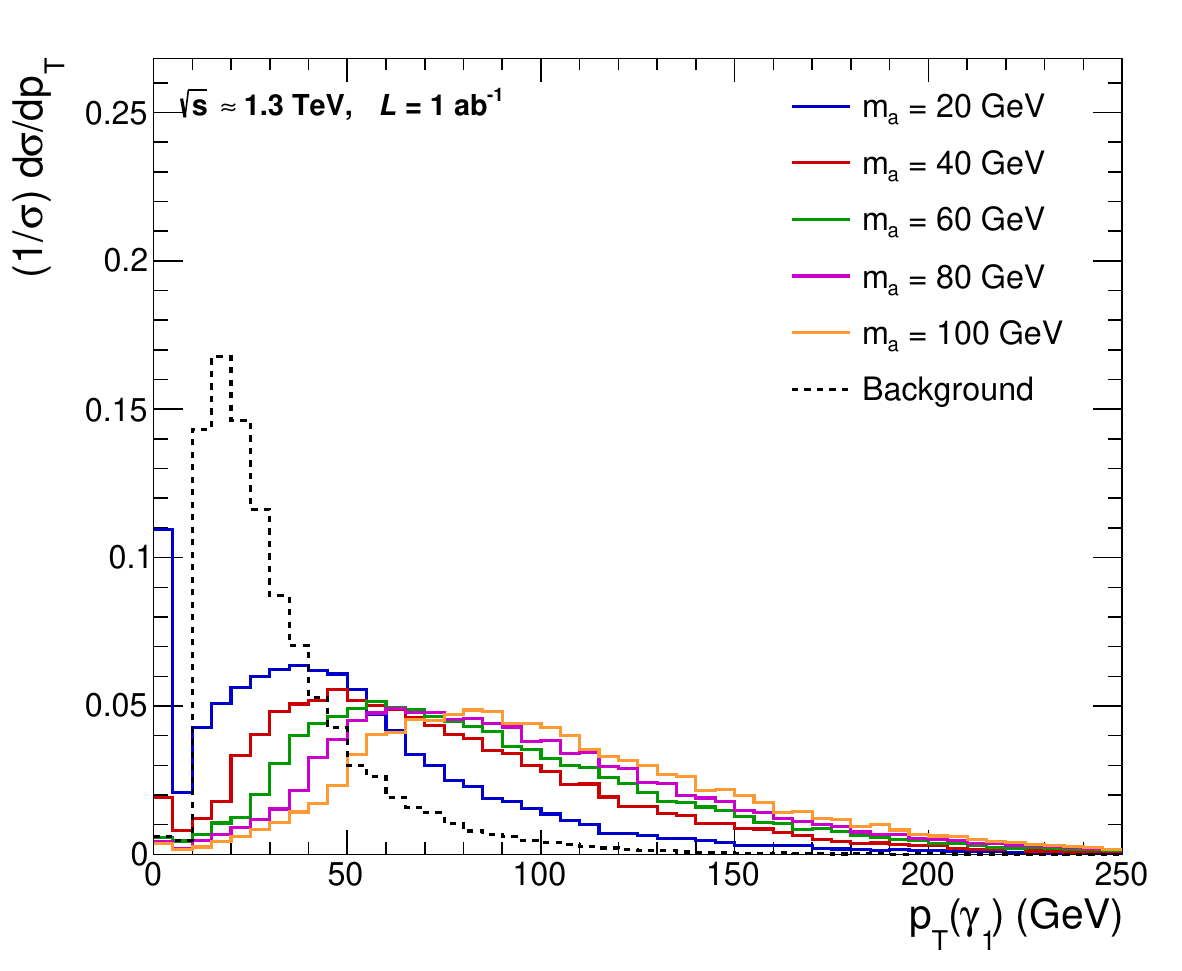}}\hspace{.015\textwidth}
  \subfloat[\label{fig:hd_photon_pt_a2}]{\includegraphics[width=.48\textwidth]{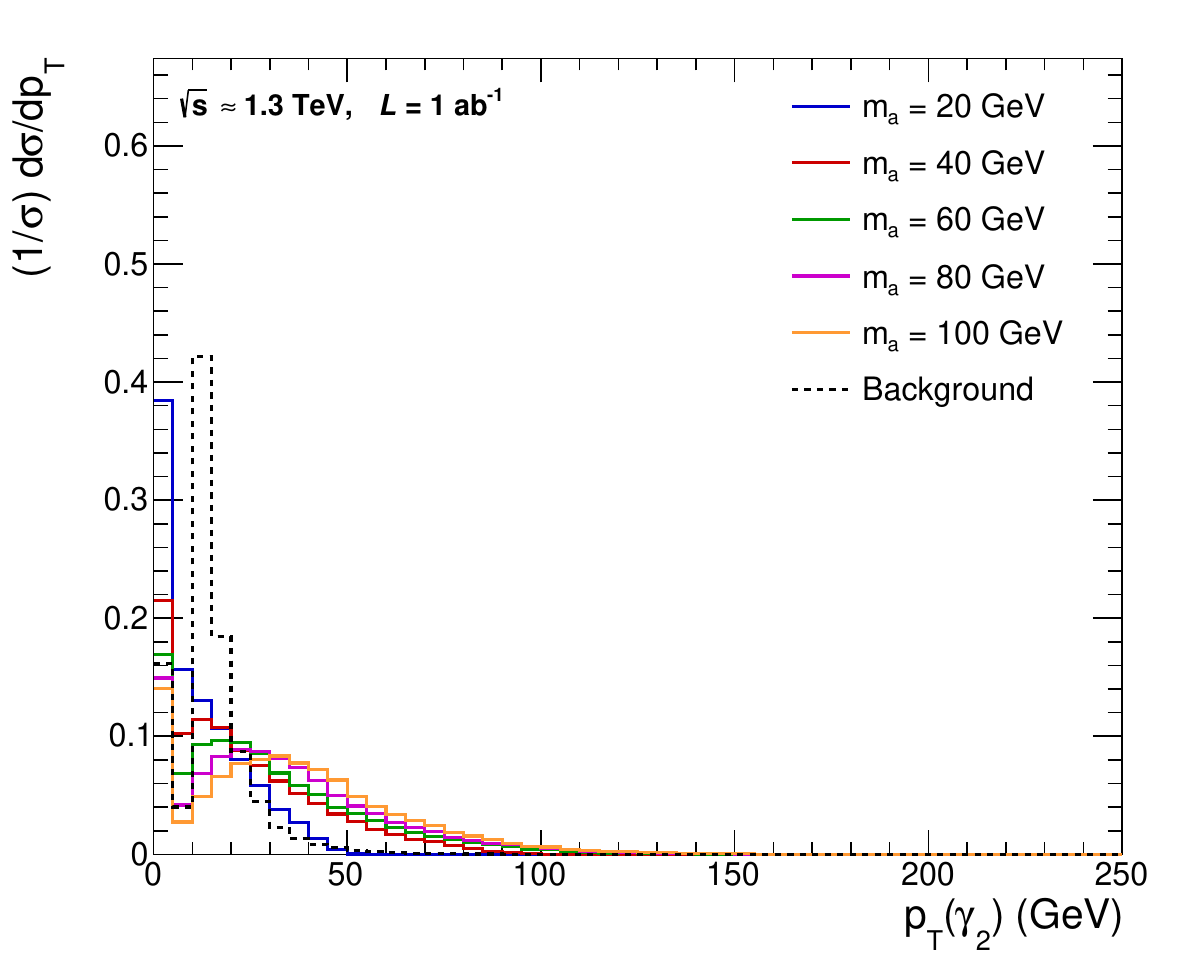}}\par\smallskip
  \subfloat[\label{fig:hd_photon_eta_a1}]{\includegraphics[width=.48\textwidth]{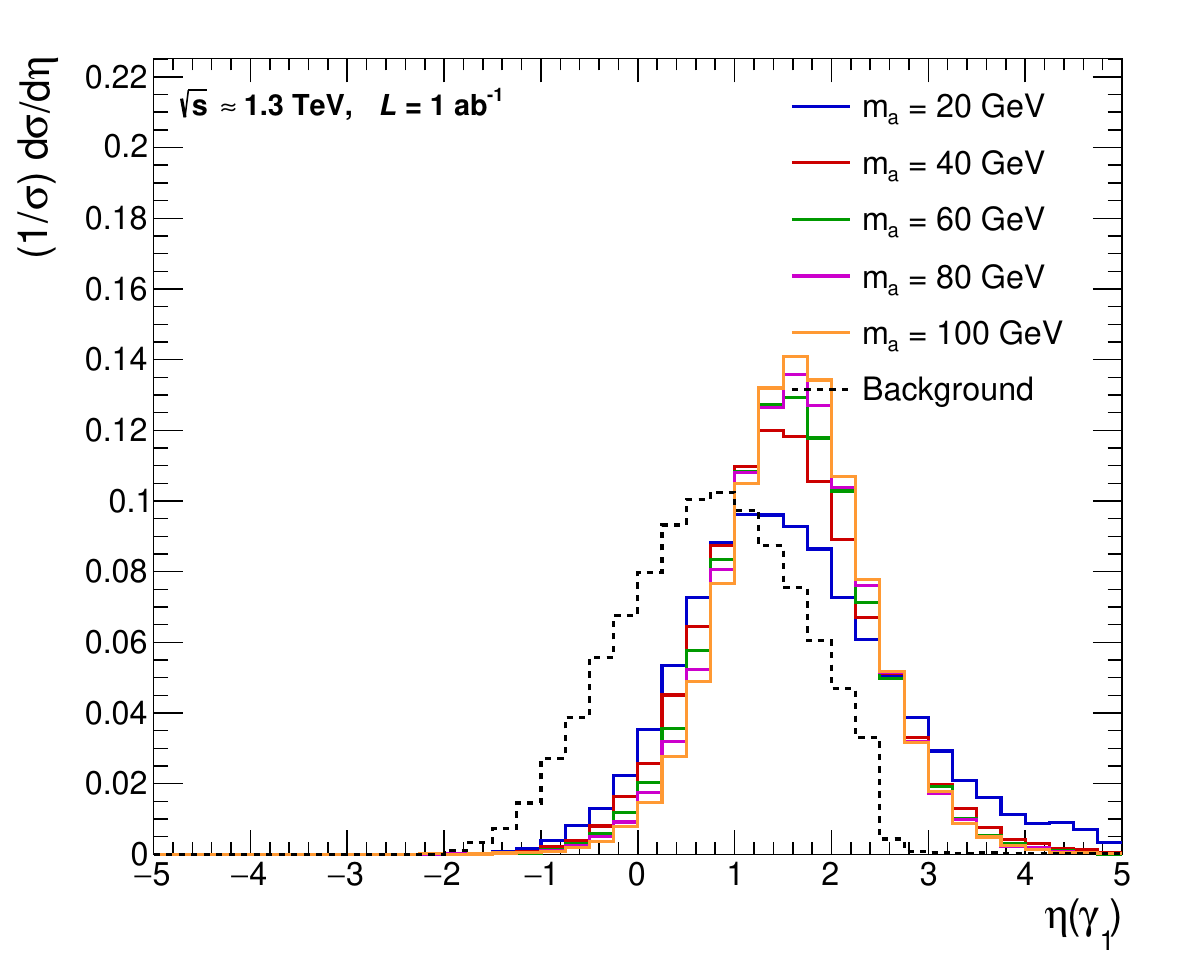}}\hspace{.015\textwidth}
  \subfloat[\label{fig:hd_photon_eta_a2}]{\includegraphics[width=.48\textwidth]{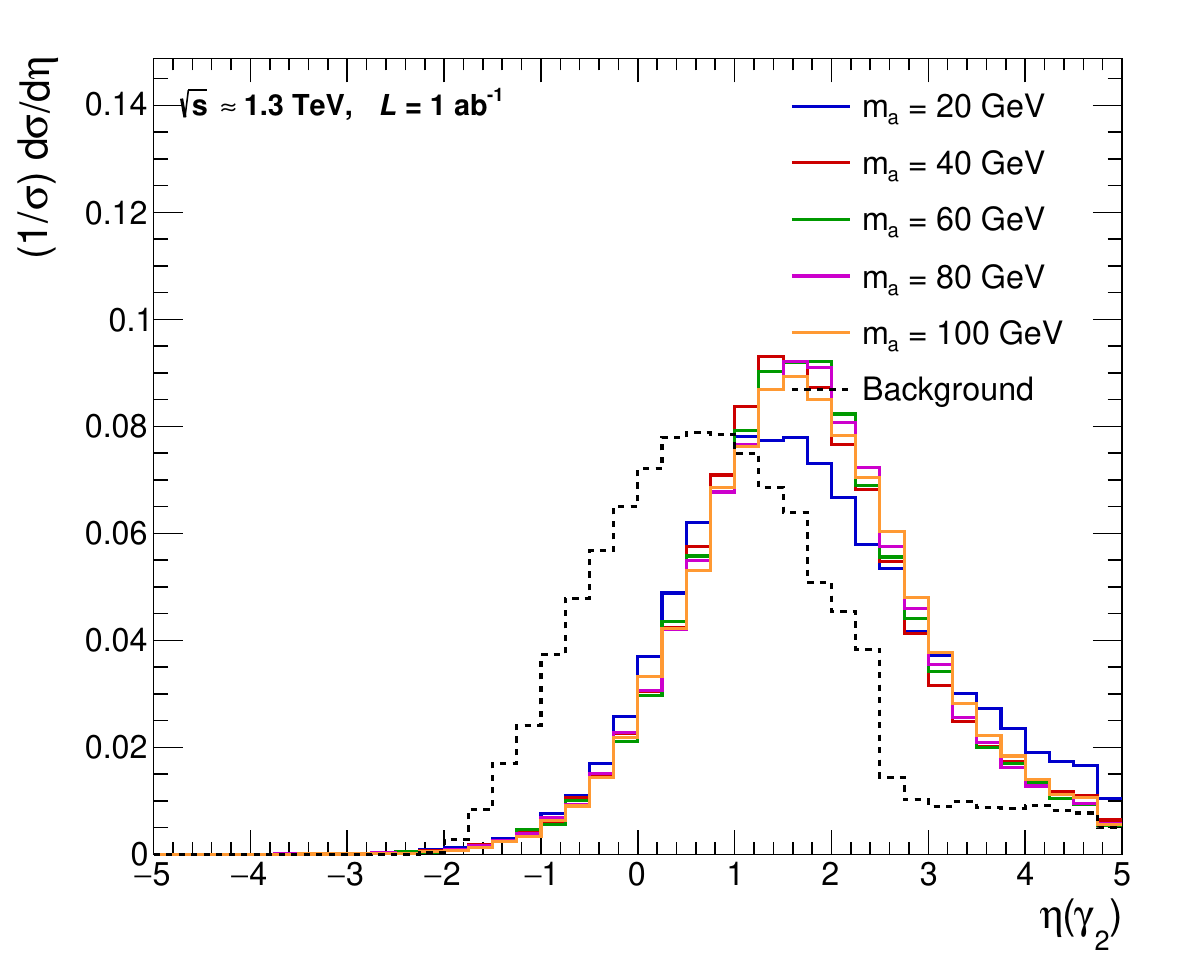}}
  \caption{Unit-normalised photon distributions at preselection in the hadronic channel. Panels (a)--(d) show $p_T(\gamma_1)$, $p_T(\gamma_2)$, $\eta(\gamma_1)$, and $\eta(\gamma_2)$, respectively. The signal mass points and the selection stage are specified in the text.}
  \label{fig:cutflow_kin}
\end{figure}

\begin{figure}[!htbp]
  \centering
  \subfloat[\label{fig:lp_photon_pt_a1}]{\includegraphics[width=.48\textwidth]{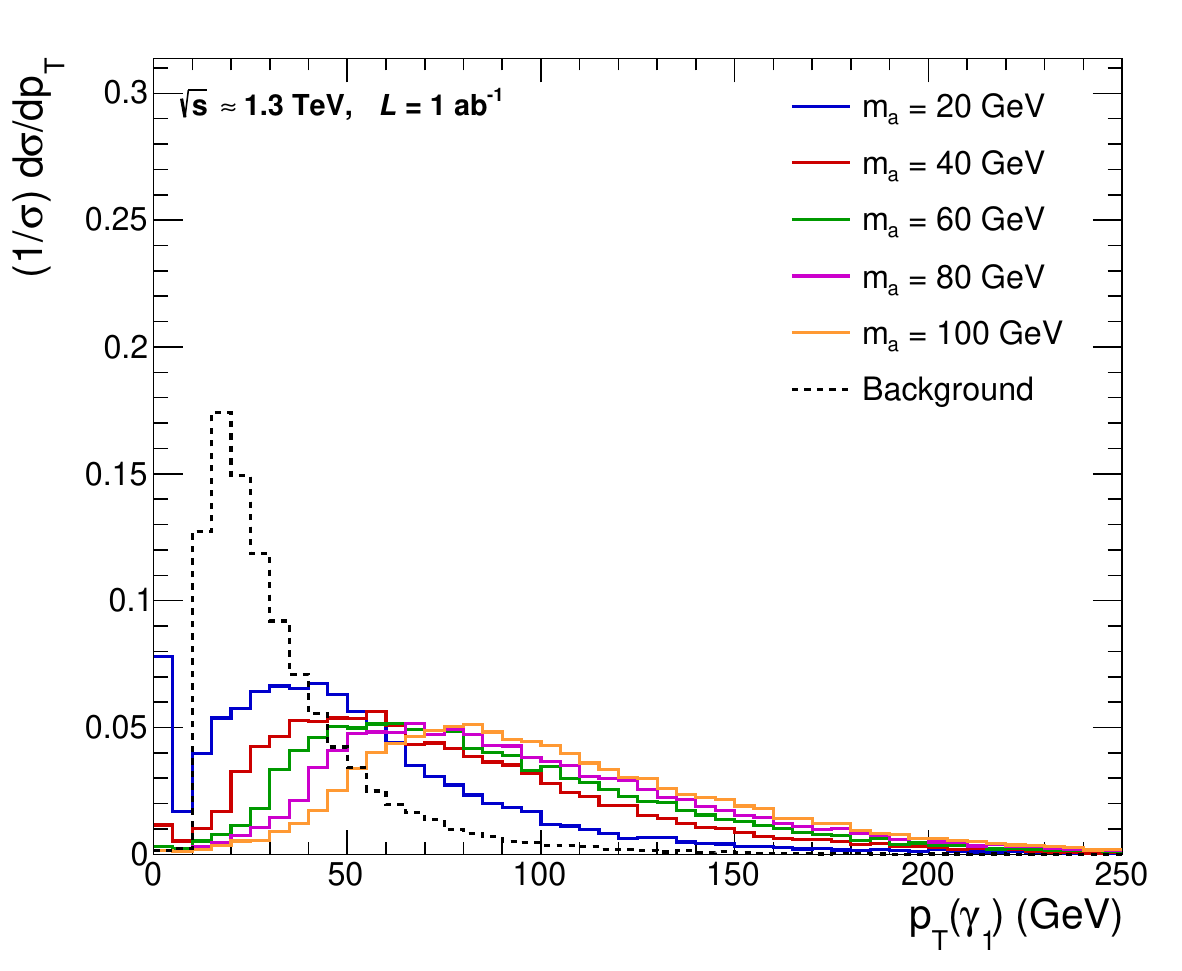}}\hspace{.015\textwidth}
  \subfloat[\label{fig:lp_photon_pt_a2}]{\includegraphics[width=.48\textwidth]{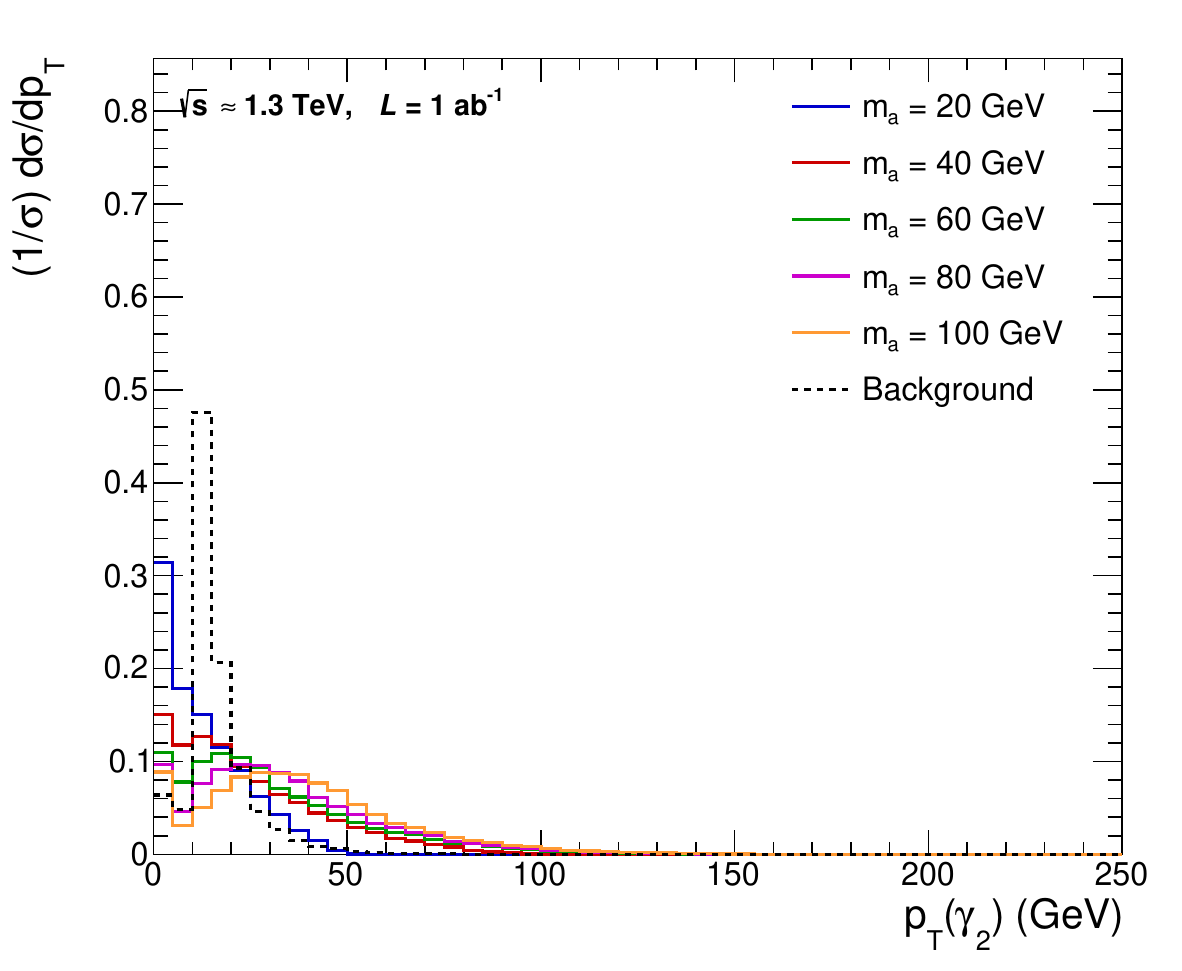}}\par\smallskip
  \subfloat[\label{fig:lp_photon_eta_a1}]{\includegraphics[width=.48\textwidth]{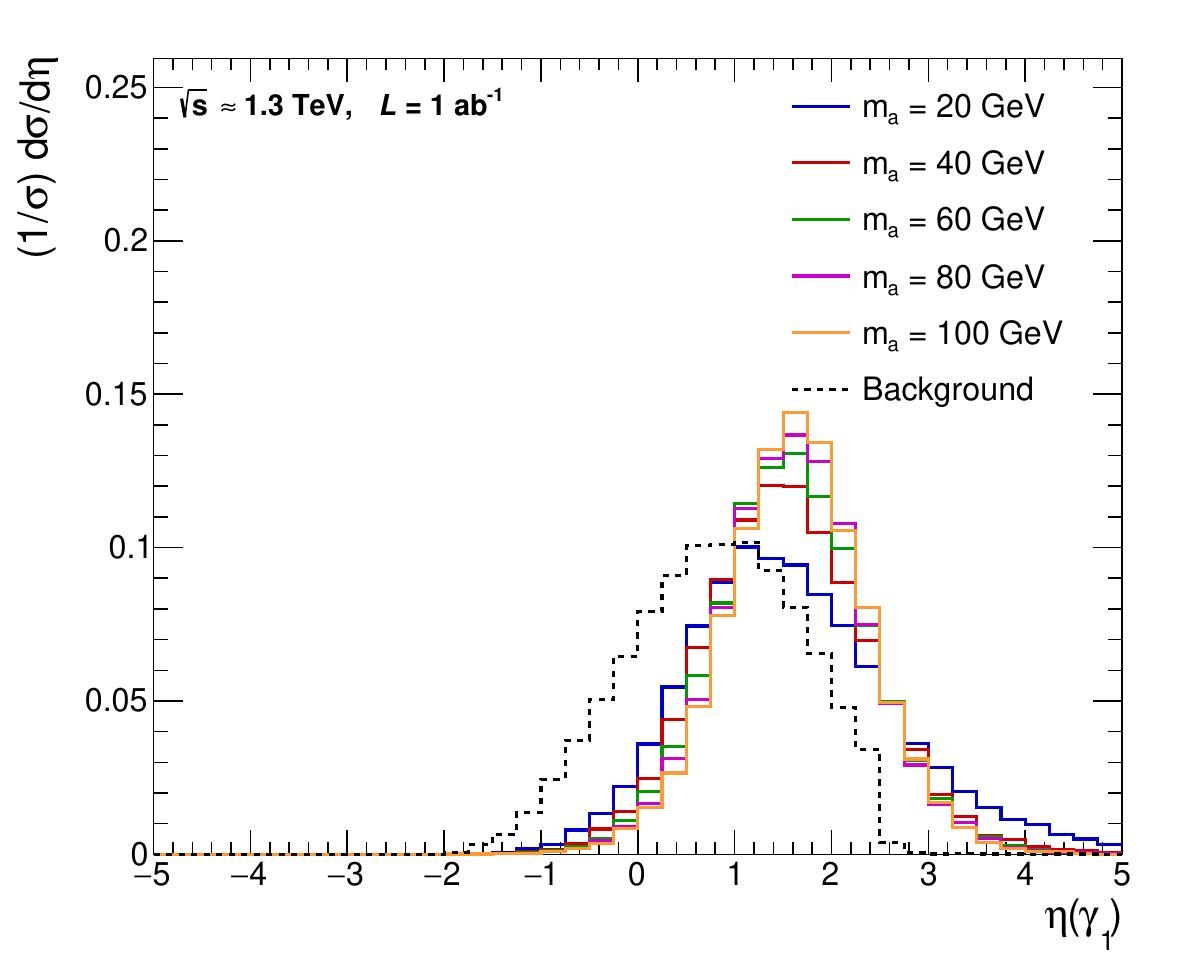}}\hspace{.015\textwidth}
  \subfloat[\label{fig:lp_photon_eta_a2}]{\includegraphics[width=.48\textwidth]{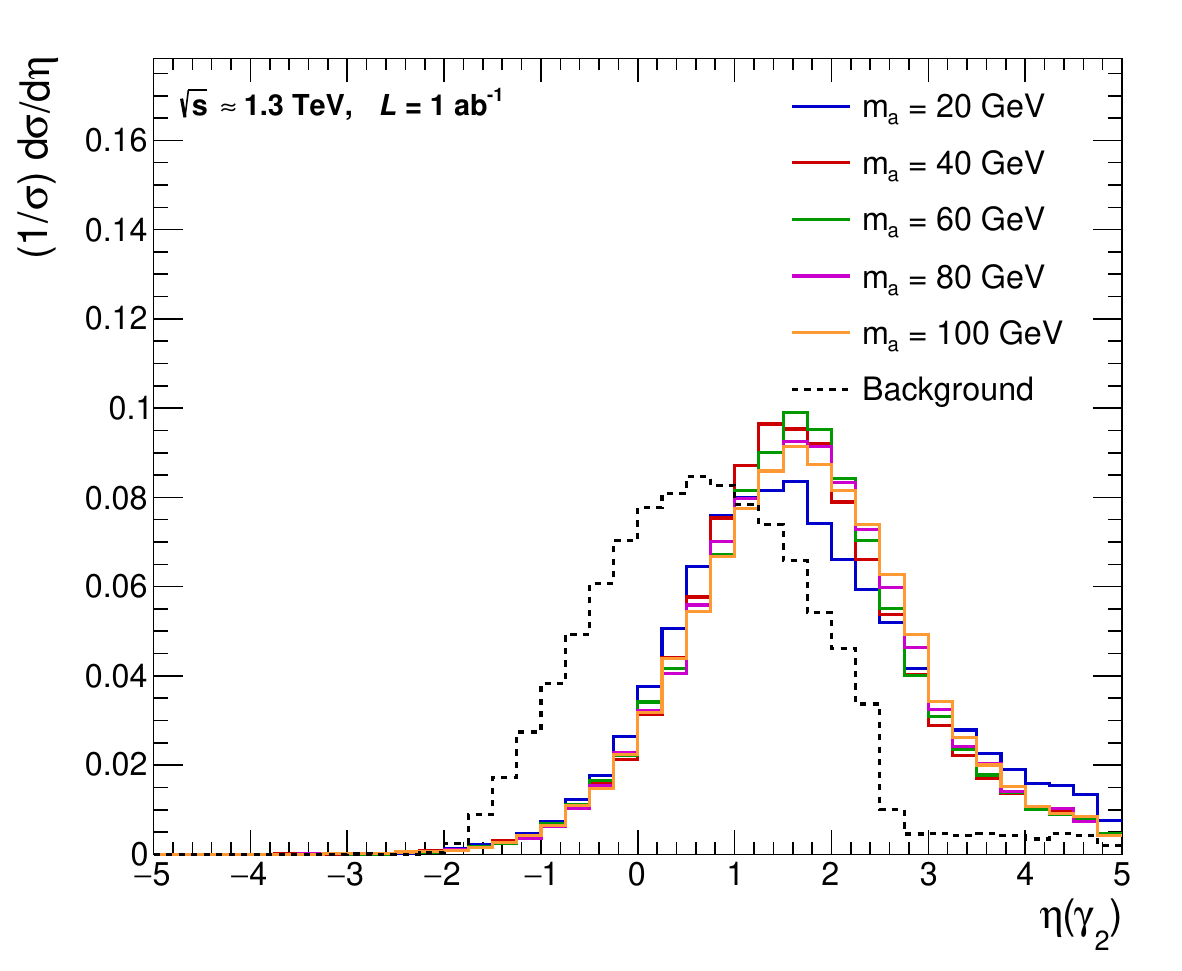}}
  \caption{Unit-normalised photon distributions at preselection in the leptonic channel. Panels (a)--(d) show $p_T(\gamma_1)$, $p_T(\gamma_2)$, $\eta(\gamma_1)$, and $\eta(\gamma_2)$, respectively. The signal mass points and the selection stage are specified in the text.}
  \label{fig:cutflow_kin_lp}
\end{figure}

Figures~\ref{fig:cutflow_kin} and~\ref{fig:cutflow_kin_lp} show the unit-normalised photon transverse-momentum and pseudorapidity distributions for the simulated SM background and signal hypotheses at $m_a=20$, $40$, $60$, $80$, and $100~\mathrm{GeV}$. These distributions are evaluated after the object requirements and before the photon kinematic cuts and the diphoton mass window. The leading and subleading photons are denoted by $\gamma_1$ and $\gamma_2$, respectively. The distributions show how the photon spectra vary with the ALP mass and provide context for the selection in Sec.~\ref{sec:selection}.

Table~\ref{tab:cutflow_all} gives the corresponding cut flows at all five benchmark masses. Within each channel, the background yields are common to all mass hypotheses before the diphoton mass requirement. The final background yield depends on the position of the mass window. The signal yields show the greater impact of the photon transverse-momentum cuts at $m_a=20~\mathrm{GeV}$.

\begin{table}[!htbp]\centering\small
\setlength{\tabcolsep}{5pt}
\begin{tabular}{l cc cc cc cc cc}
\toprule
 & \multicolumn{2}{c}{$m_a=20$~GeV} & \multicolumn{2}{c}{$m_a=40$~GeV} & \multicolumn{2}{c}{$m_a=60$~GeV} & \multicolumn{2}{c}{$m_a=80$~GeV} & \multicolumn{2}{c}{$m_a=100$~GeV} \\
\cmidrule(lr){2-3}\cmidrule(lr){4-5}\cmidrule(lr){6-7}\cmidrule(lr){8-9}\cmidrule(lr){10-11}
Selection & $S$ & $B$ & $S$ & $B$ & $S$ & $B$ & $S$ & $B$ & $S$ & $B$ \\
\midrule
\multicolumn{11}{l}{\textit{Hadronic channel}} \\
Generated                          & 52.5 & 202  & 41.7 & 202  & 32.7 & 202  & 25.4 & 202  & 19.7 & 202  \\
$p_T(\gamma_1)>40$~GeV             & 15.3 & 34.0 & 20.9 & 34.0 & 19.1 & 34.0 & 15.7 & 34.0 & 12.3 & 34.0 \\
$p_T(\gamma_2)>20$~GeV             & 4.81 & 14.1 & 11.2 & 14.1 & 11.6 & 14.1 & 10.8 & 14.1 & 9.20 & 14.1 \\
$0.5<\eta(\gamma_{1,2})<5$    & 4.18 & 7.40 & 10.2 & 7.40 & 10.3 & 7.40 & 9.36 & 7.40 & 7.87 & 7.40 \\
$|m_{\gamma\gamma}-m_a|<3$~GeV     & 4.13 & 0.12 & 10.0 & 0.27 & 9.87 & 0.42 & 8.71 & 0.59 & 6.99 & 0.30 \\ \hline
$S/\sqrt{B}$ & \multicolumn{2}{c}{12.06} & \multicolumn{2}{c}{19.40} & \multicolumn{2}{c}{15.20} & \multicolumn{2}{c}{11.36} & \multicolumn{2}{c}{12.86} \\
\midrule \hline
\multicolumn{11}{l}{\textit{Leptonic channel}} \\
Generated                          & 17.5 & 67.5 & 13.9 & 67.5 & 10.9 & 67.5 & 8.46 & 67.5 & 6.57 & 67.5 \\
$p_T(\gamma_1)>40$~GeV             & 4.82 & 10.9 & 6.46 & 10.9 & 5.82 & 10.9 & 4.74 & 10.9 & 3.78 & 10.9 \\
$p_T(\gamma_2)>20$~GeV             & 1.54 & 4.70 & 3.56 & 4.70 & 3.64 & 4.70 & 3.36 & 4.70 & 2.94 & 4.70 \\
$0.5<\eta(\gamma_{1,2})<5$    & 1.33 & 2.53 & 3.23 & 2.53 & 3.24 & 2.53 & 2.90 & 2.53 & 2.50 & 2.53 \\
$|m_{\gamma\gamma}-m_a|<3$~GeV     & 1.31 & 0.04 & 3.18 & 0.09 & 3.12 & 0.17 & 2.70 & 0.19 & 2.23 & 0.12 \\ \hline
$S/\sqrt{B}$ & \multicolumn{2}{c}{6.31} & \multicolumn{2}{c}{10.66} & \multicolumn{2}{c}{7.53} & \multicolumn{2}{c}{6.26} & \multicolumn{2}{c}{6.36} \\
\bottomrule
\end{tabular}
\caption{Expected signal ($S$) and background ($B$) yields at $\mathcal{L}_{\mathrm{int}}=1~\mathrm{ab}^{-1}$ for the five benchmark masses. The selection requirements are applied in the order shown. The object requirements are described in the main text. Within each channel, the same background sample is used for all mass hypotheses. The mass window is centred on the corresponding $m_a$. The $S/\sqrt{B}$ rows give a comparison metric.}
\label{tab:cutflow_all}
\end{table}

\subsection*{Angular distributions at preselection}

Figures~\ref{fig:kin_hd}--\ref{fig:kin_lp_angles} show unit-normalised angular distributions for the same signal masses and simulated SM background at preselection. The binned yields entering the statistical analysis are evaluated after the full event selection, including the mass window. The signed azimuthal separation follows Sec.~\ref{sec:observables}. The labels $j_1$ and $j_2$ denote the two leading non-$b$-tagged jets used in hadronic reconstruction. In the plots, $\bar b$ denotes the reconstructed $b$-tagged jet candidate $j_b$.

\subsubsection*{Hadronic channel}

\begin{figure}[!htbp]
  \centering
  \subfloat[\label{fig:hd_dphi_a1_j1}]{\includegraphics[width=.48\textwidth]{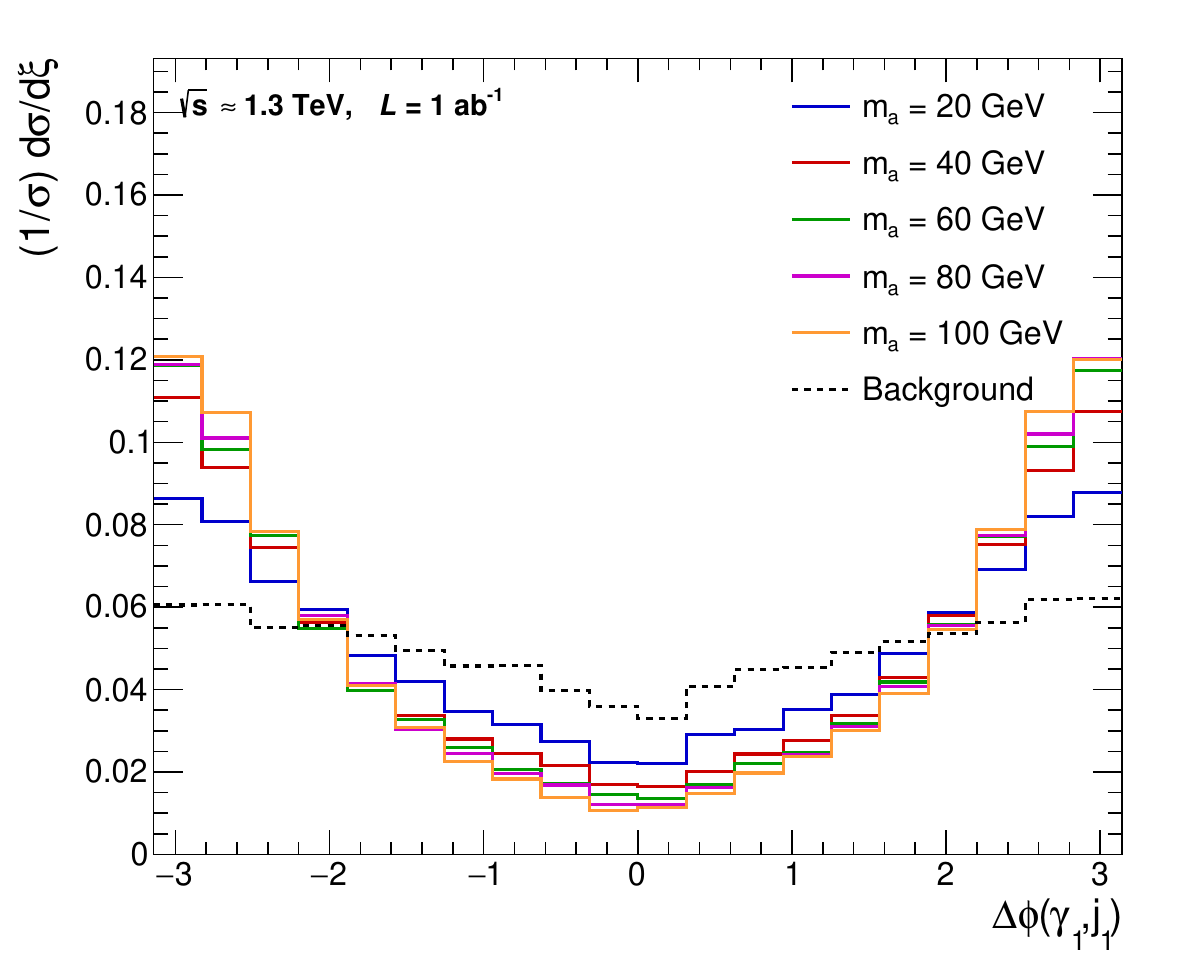}}\hspace{.015\textwidth}
  \subfloat[\label{fig:hd_dphi_a1_j2}]{\includegraphics[width=.48\textwidth]{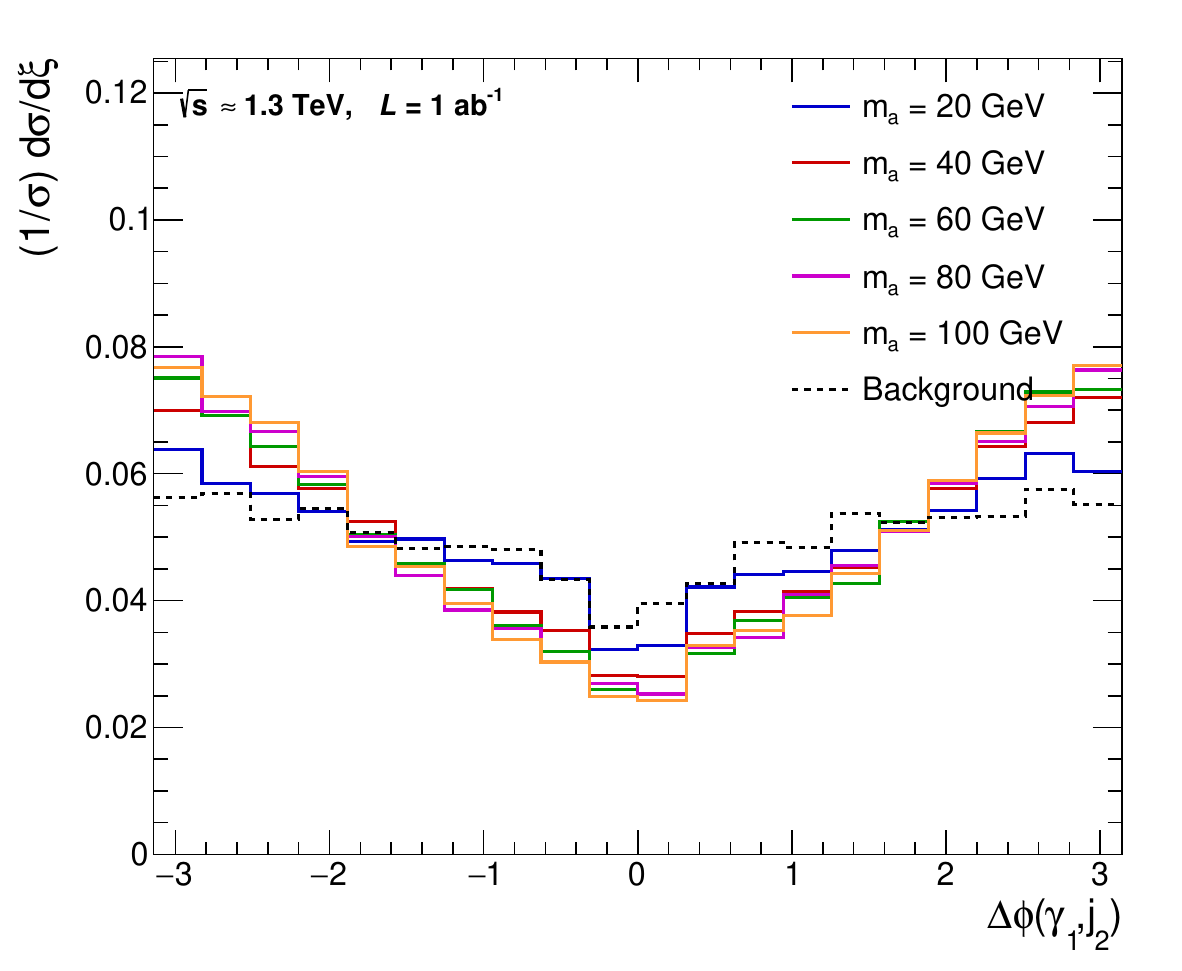}}\par\smallskip
  \subfloat[\label{fig:hd_dphi_a1_bbar}]{\includegraphics[width=.48\textwidth]{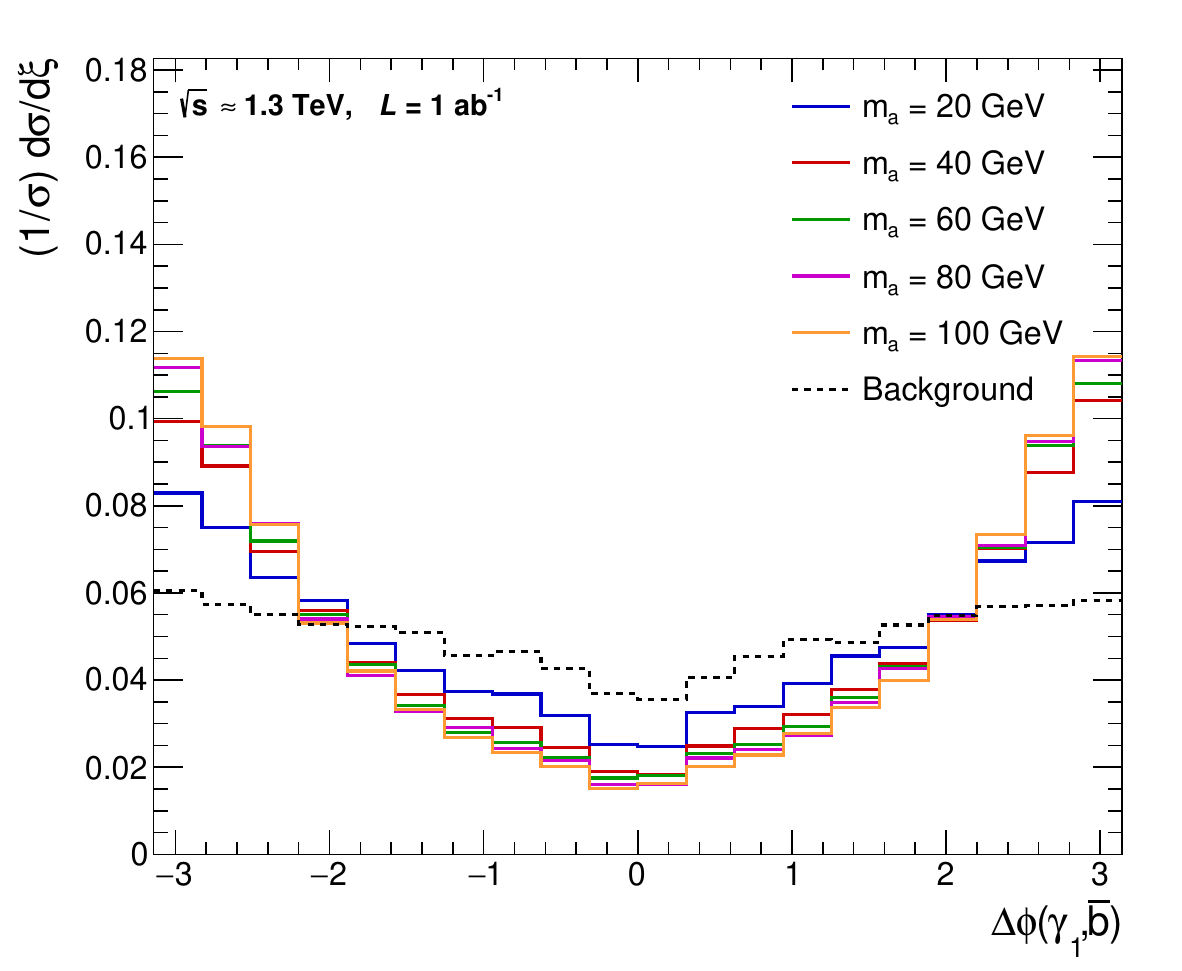}}\hspace{.015\textwidth}
  \subfloat[\label{fig:hd_dphi_a2_bbar}]{\includegraphics[width=.48\textwidth]{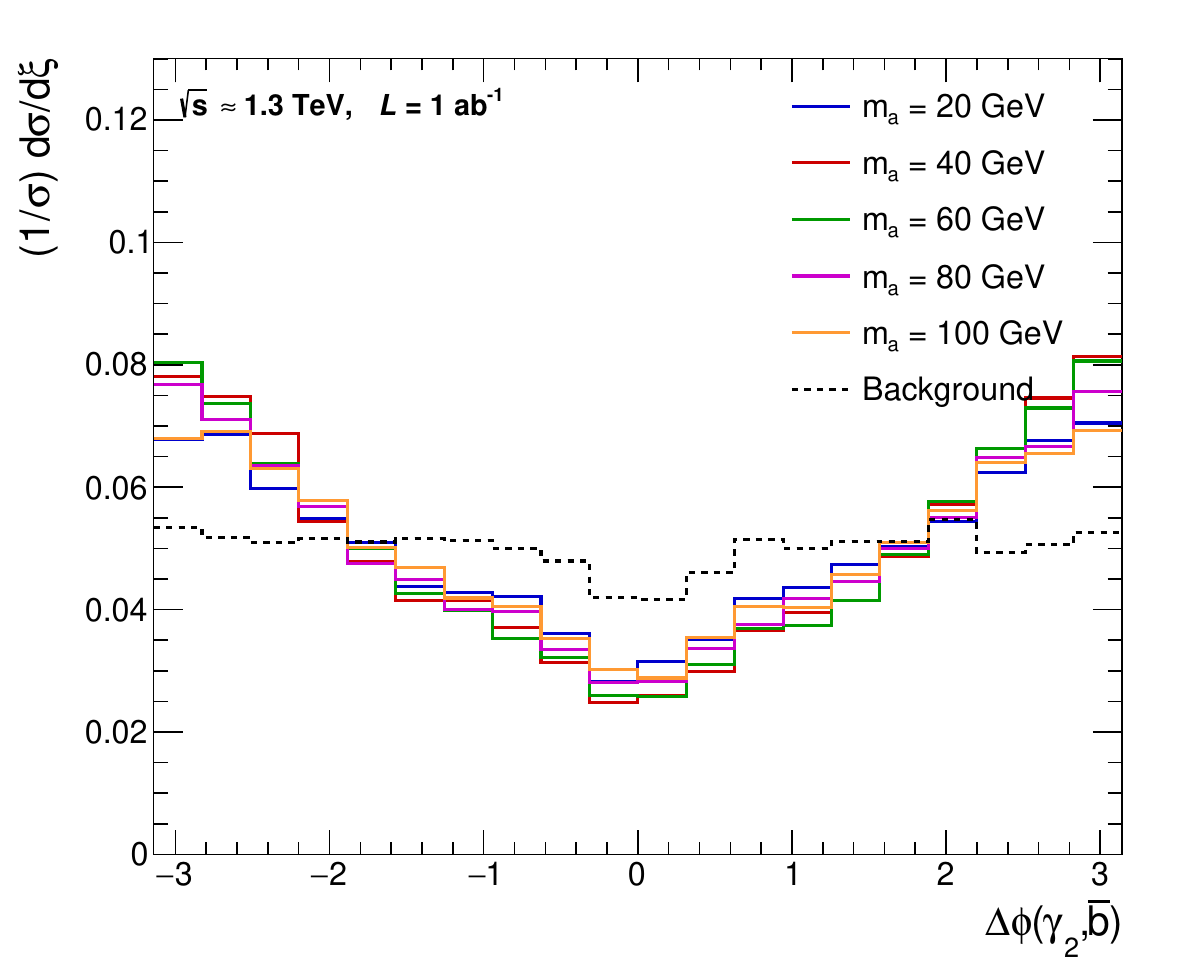}}
  \caption{Normalised photon--jet azimuthal distributions at preselection in the hadronic channel. Panels (a)--(d) show $\Delta\phi(\gamma_1,j_1)$, $\Delta\phi(\gamma_1,j_2)$, $\Delta\phi(\gamma_1,j_b)$, and $\Delta\phi(\gamma_2,j_b)$, respectively.}
  \label{fig:kin_hd}
\end{figure}

\begin{figure}[!htbp]
  \centering
  \subfloat[\label{fig:hd_dphi_j1_j2}]{\includegraphics[width=.48\textwidth]{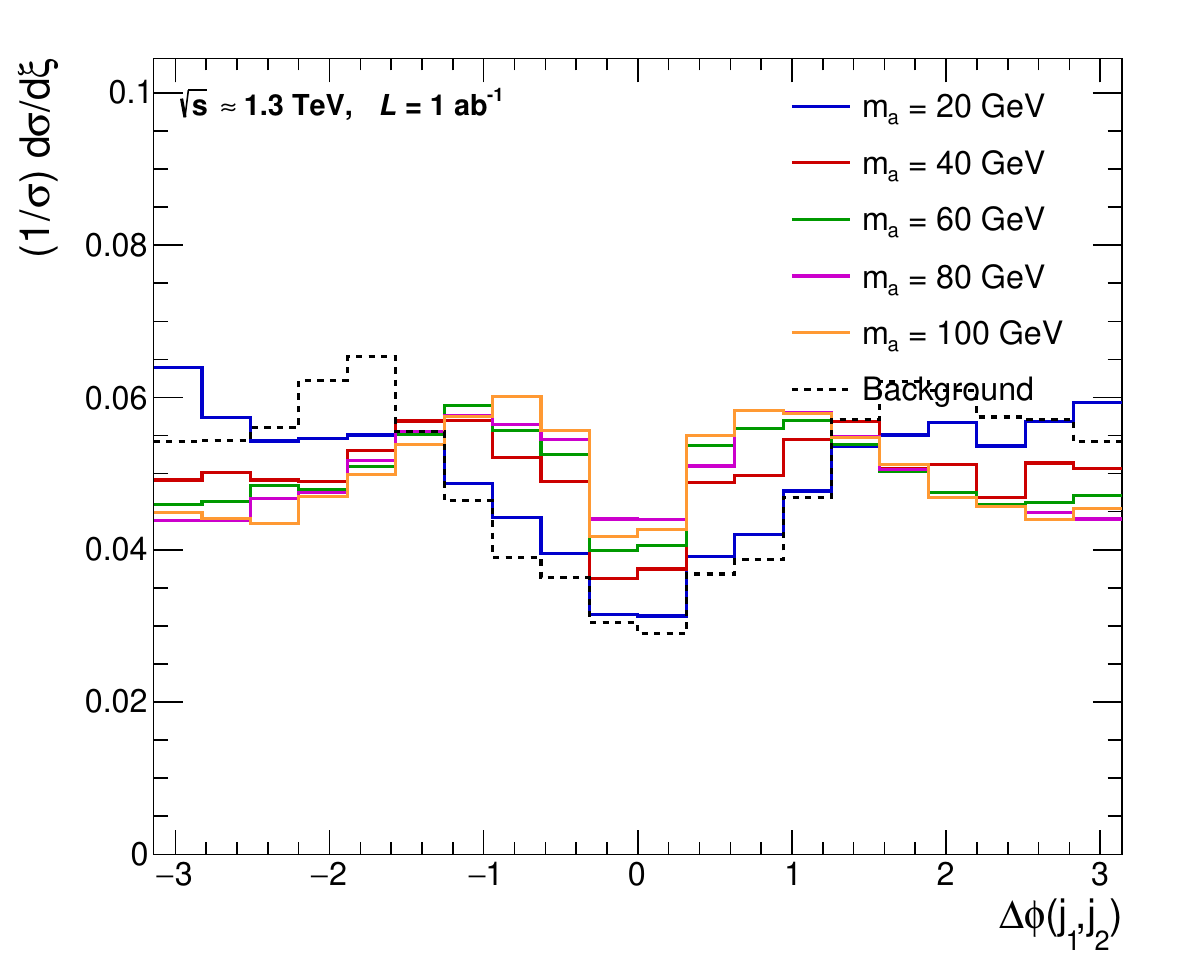}}
  \subfloat[\label{fig:hd_dphi_j1_bbar}]{\includegraphics[width=.48\textwidth]{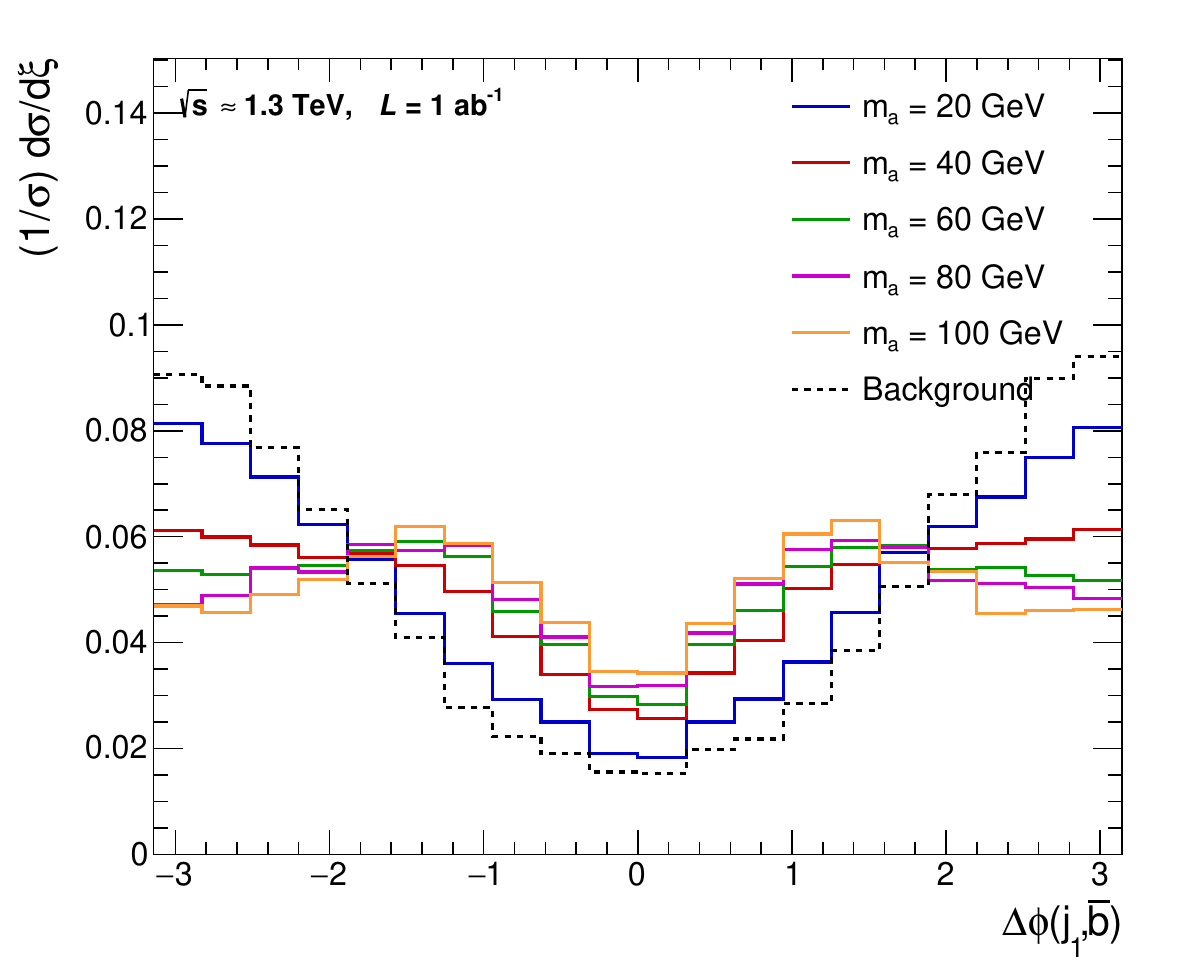}}\\
  \subfloat[\label{fig:hd_cos_bbar}]{\includegraphics[width=.48\textwidth]{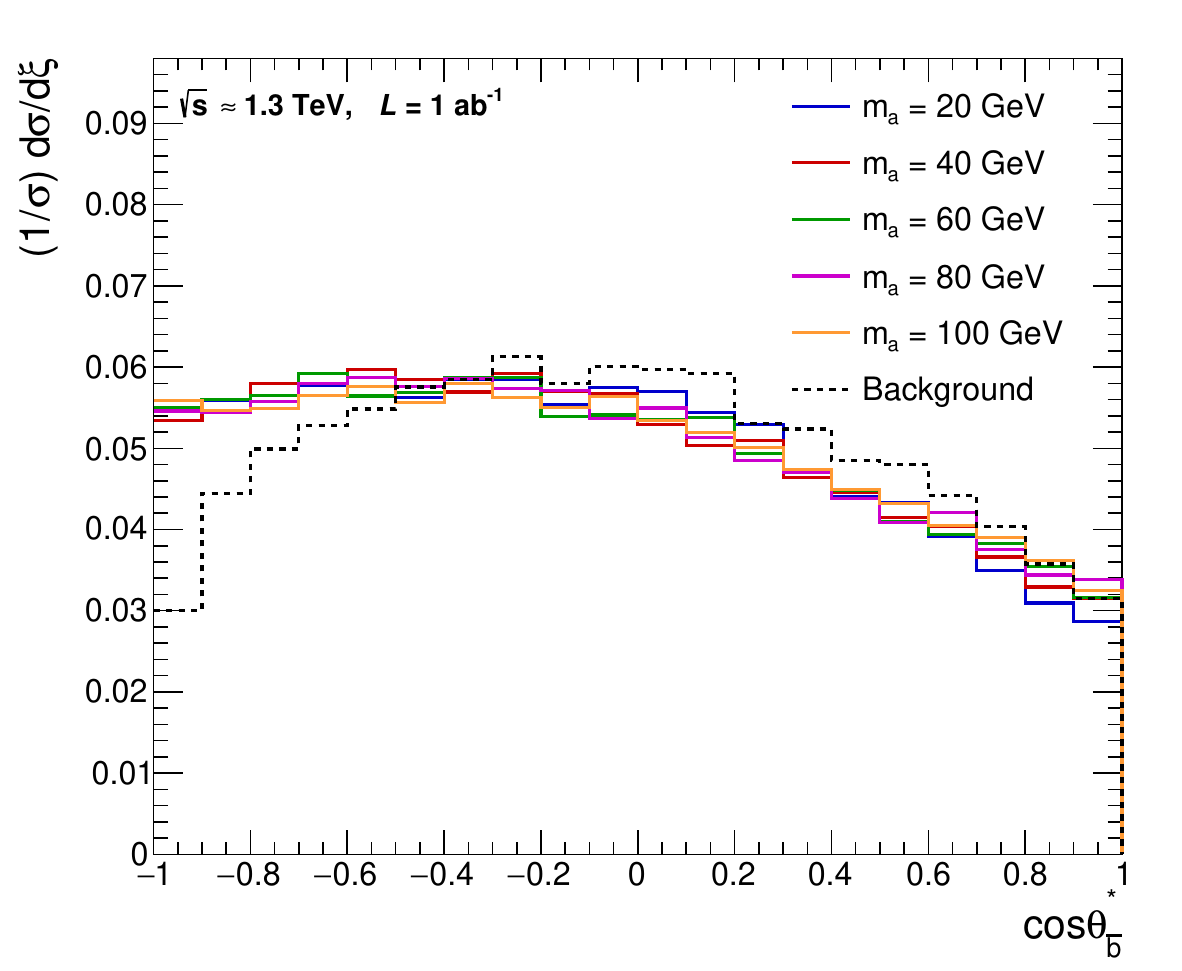}}
  \caption{Normalised distributions of angular observables formed from the hadronic antitop candidate. Panels (a) and (b) show $\Delta\phi(j_1,j_2)$ and $\Delta\phi(j_1,j_b)$. Panel (c) shows the tagged-jet helicity angle $\cos\theta_{j_b}^*$. The selection is the same as in Fig.~\ref{fig:kin_hd}.}
  \label{fig:kin_hd_angles}
\end{figure}

Figures~\ref{fig:kin_hd} and~\ref{fig:kin_hd_angles} group the hadronic observables by the objects used to construct them. The photon--jet observables correlate the diphoton system with the reconstructed antitop decay products. The photon-free observables describe the decay system itself. The tagged-jet helicity angle uses the reconstructed antitop rest frame and is sensitive to the antitop polarisation through the analysing power discussed in Sec.~\ref{sec:observables}. The nominal Poisson fit uses the leading-photon--leading-jet separation $\Delta\phi(\gamma_1,j_1)$, shown in panel (a) of Fig.~\ref{fig:kin_hd}.

\subsubsection*{Leptonic channel}

\begin{figure}[!htbp]
  \centering
  \subfloat[\label{fig:lp_dphi_a1_bbar}]{\includegraphics[width=.48\textwidth]{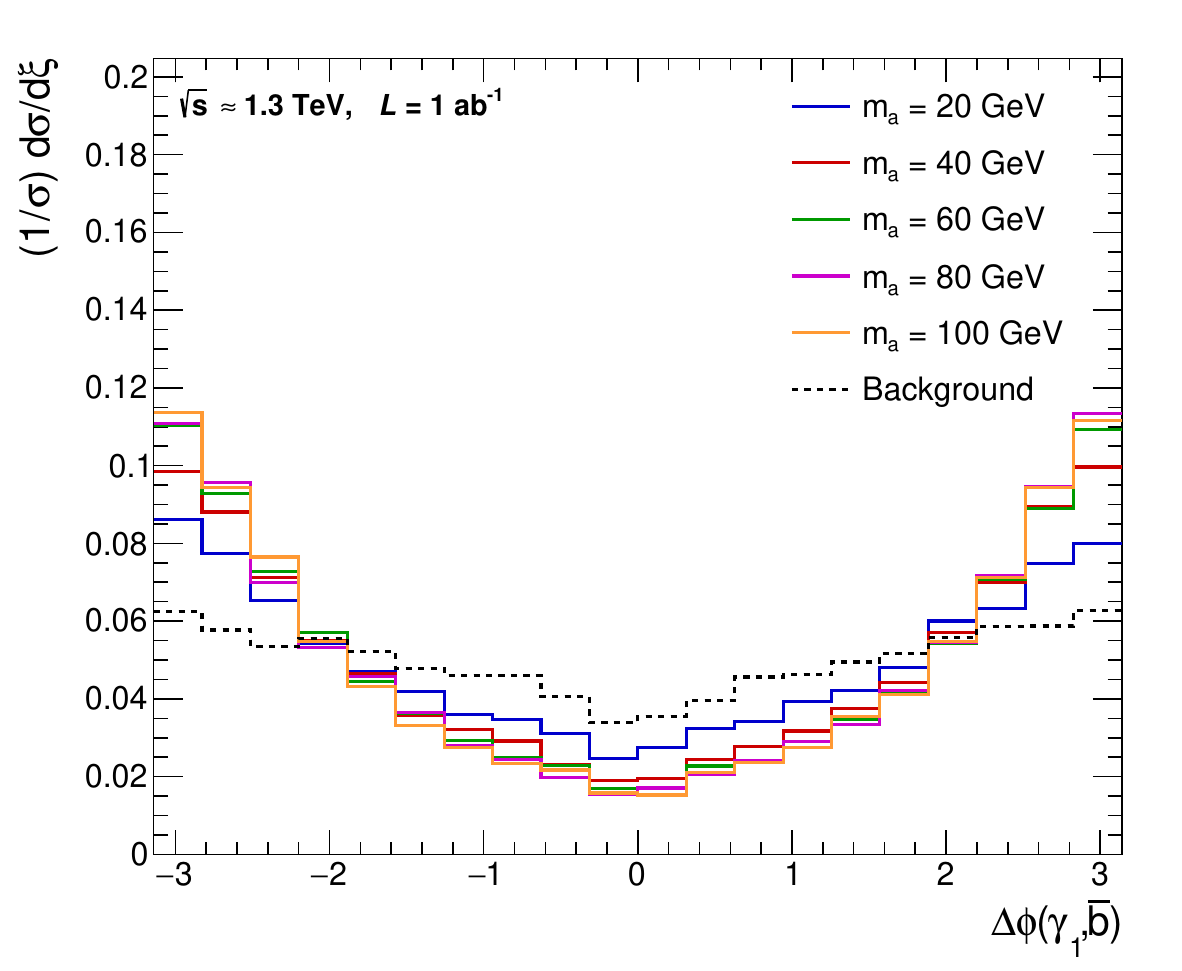}}\hspace{.015\textwidth}
  \subfloat[\label{fig:lp_dphi_a2_bbar}]{\includegraphics[width=.48\textwidth]{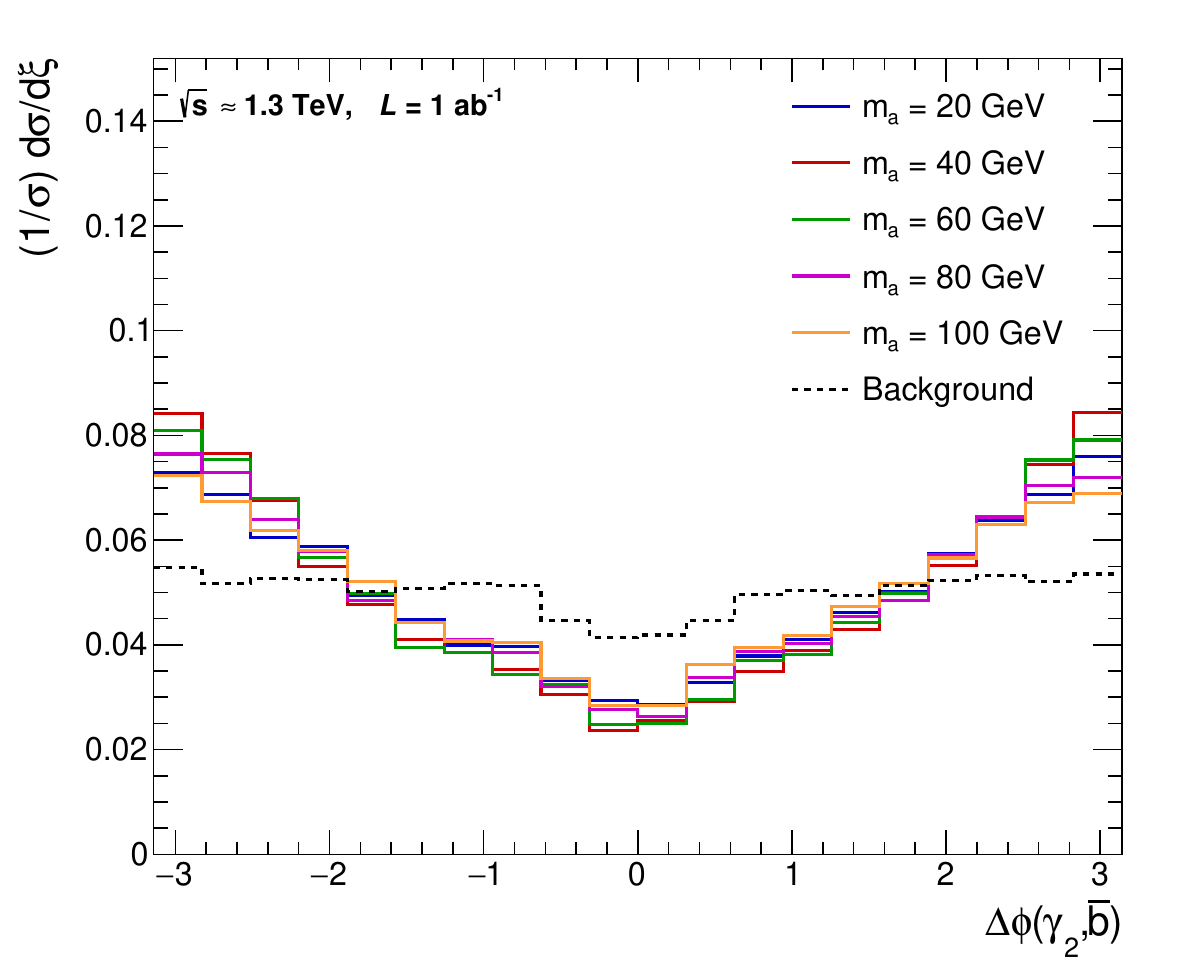}}\par\smallskip
  \subfloat[\label{fig:lp_dphi_a1_lep}]{\includegraphics[width=.48\textwidth]{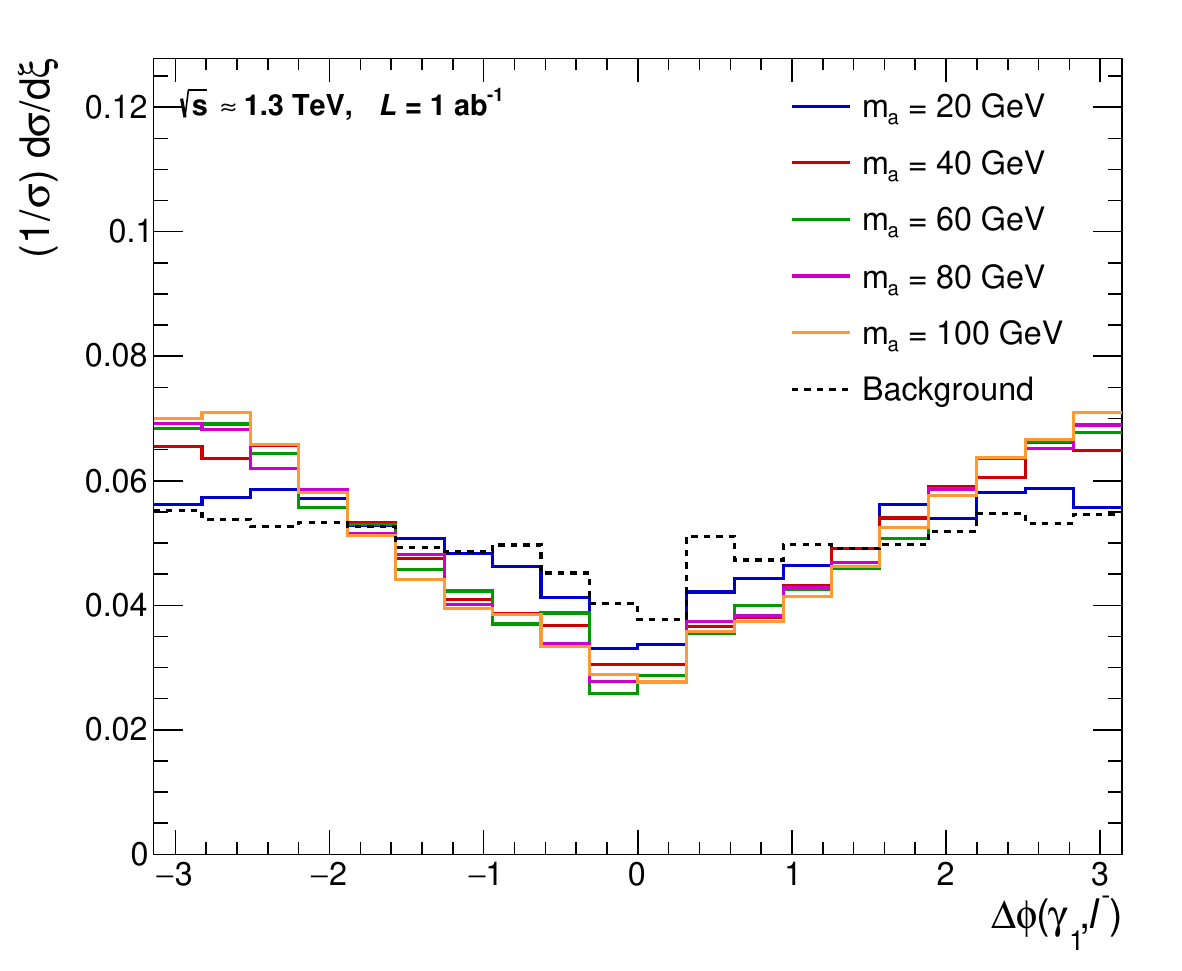}}\hspace{.015\textwidth}
  \subfloat[\label{fig:lp_dphi_a2_lep}]{\includegraphics[width=.48\textwidth]{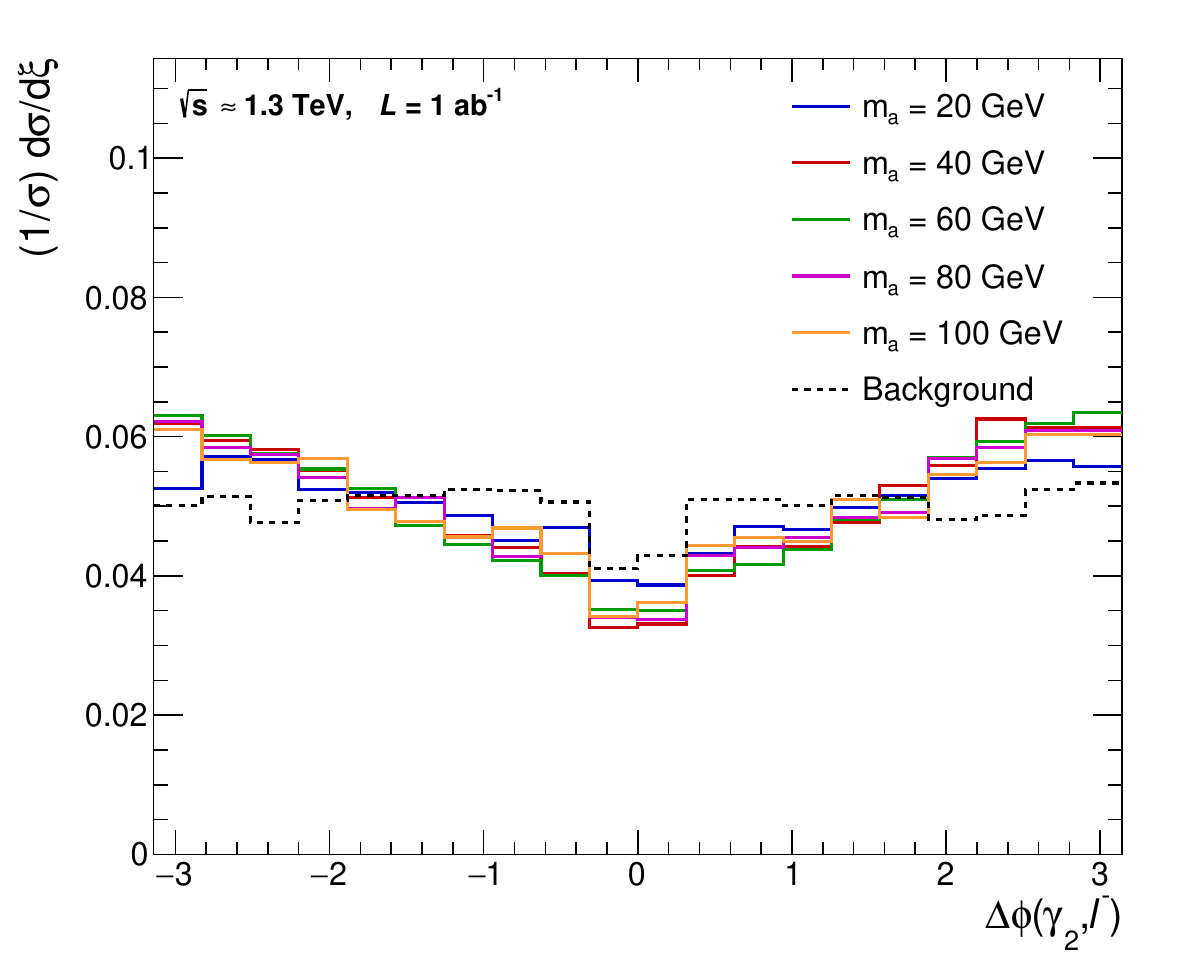}}
  \caption{Normalised azimuthal distributions at preselection in the leptonic channel. Panels (a)--(d) show $\Delta\phi(\gamma_1,j_b)$, $\Delta\phi(\gamma_2,j_b)$, $\Delta\phi(\gamma_1,\ell^-)$, and $\Delta\phi(\gamma_2,\ell^-)$, respectively.}
  \label{fig:kin_lp}
\end{figure}

\begin{figure}[!htbp]
  \centering
  \subfloat[\label{fig:lp_dphi_lep_bbar}]{\includegraphics[width=.48\textwidth]{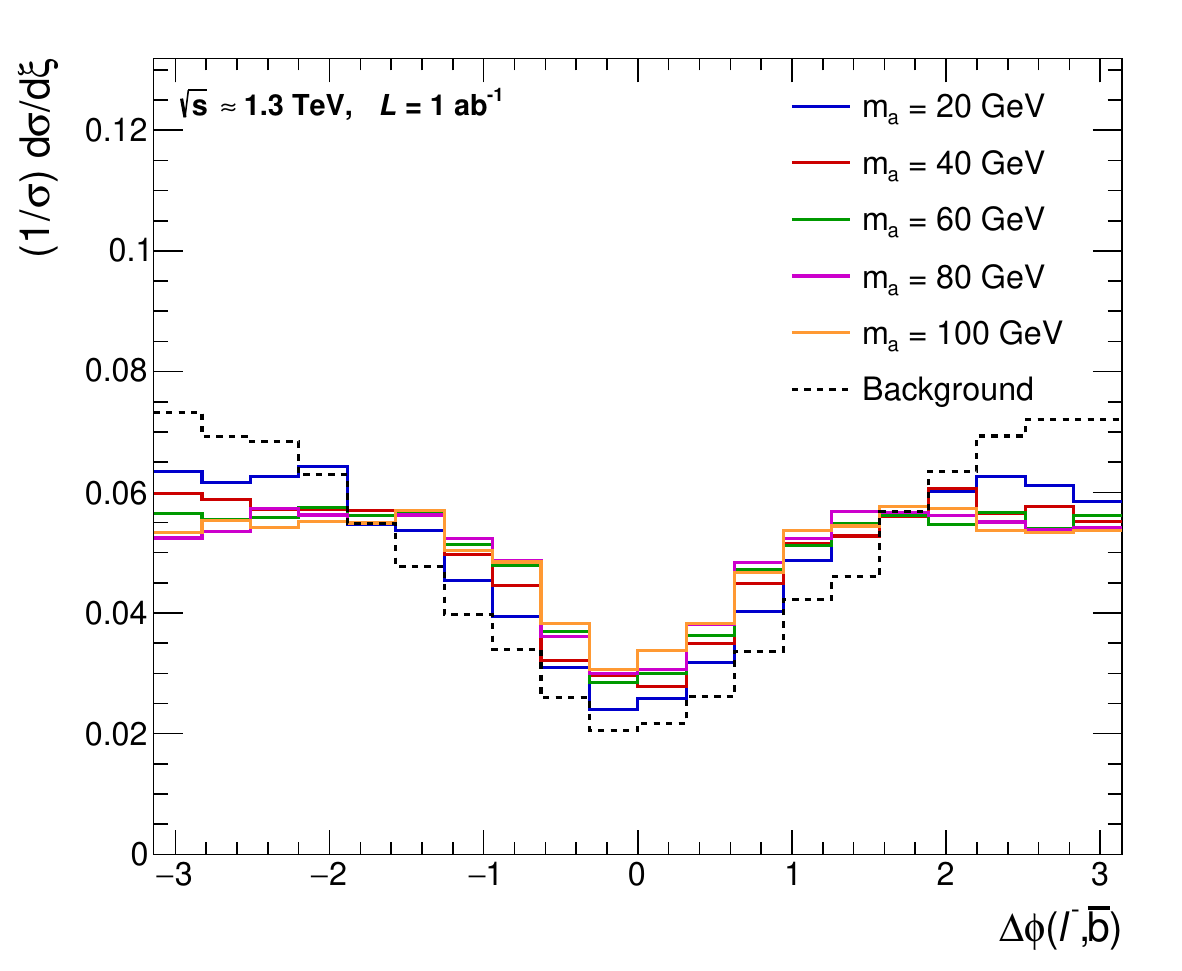}}\hspace{.015\textwidth}
  \subfloat[\label{fig:lp_cost_lep}]{\includegraphics[width=.48\textwidth]{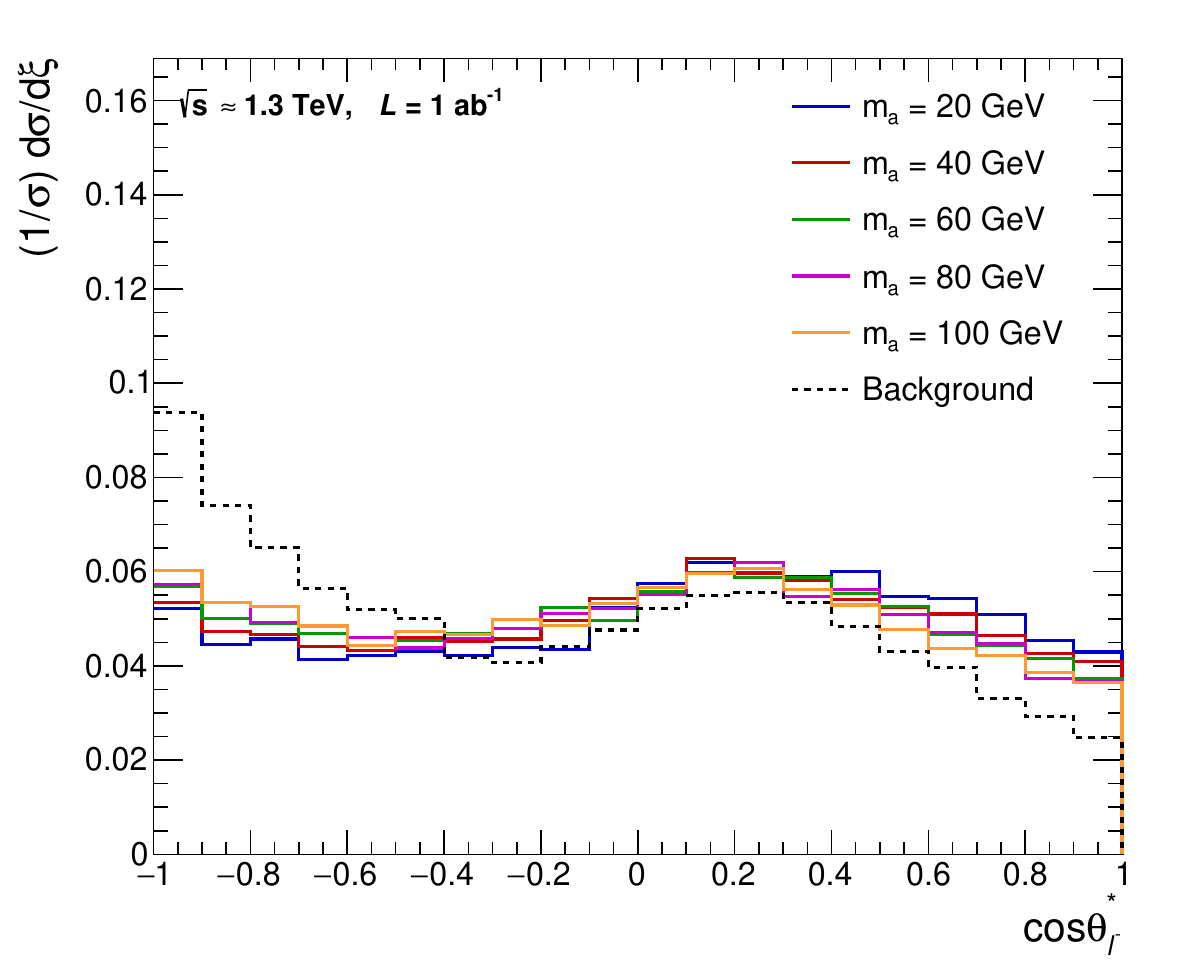}}
  \caption{Normalised distributions of (a) the lepton--tagged-jet azimuthal separation $\Delta\phi(\ell^-,j_b)$ and (b) the charged-lepton helicity angle $\cos\theta_\ell^*$. The selection is the same as in Fig.~\ref{fig:kin_lp}.}
  \label{fig:kin_lp_angles}
\end{figure}

Figures~\ref{fig:kin_lp} and~\ref{fig:kin_lp_angles} show the corresponding leptonic-channel distributions. The nominal fit uses $\Delta\phi(\gamma_1,j_b)$, shown in panel (a) of Fig.~\ref{fig:kin_lp}. The azimuthal separations use the measured photon, charged-lepton, and tagged-jet directions. The charged-lepton helicity angle additionally depends on the inferred antineutrino momentum used to reconstruct the antitop rest frame. Its detector-level shape therefore depends on the reconstruction procedure as well as the charged lepton's spin analysing power.

\subsection*{Gaussian rate-only and angular cross-checks}

\begin{figure}[!htbp]
  \centering
  \includegraphics[width=.54\textwidth]{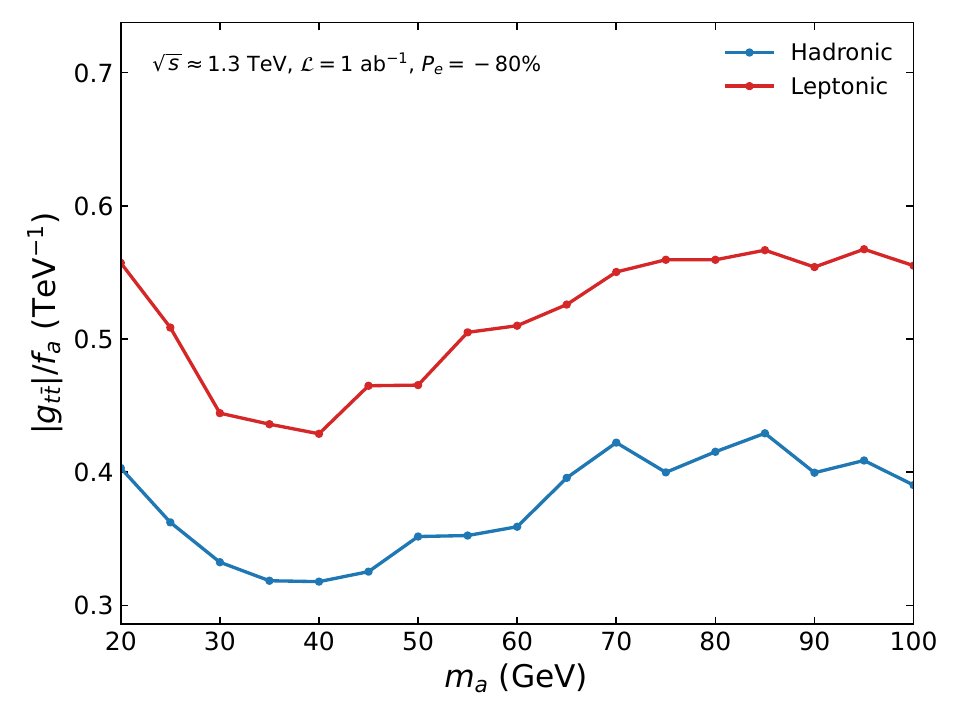}
  \caption{Expected $95\%$ confidence-level upper limits on $|g_{t\bar t}|/f_a$ from the Gaussian rate-only analysis at $\mathcal{L}_{\mathrm{int}}=1~\mathrm{ab}^{-1}$. Each curve uses a single bin containing the total selected yield in the corresponding channel.}
  \label{fig:chi1bin}
\end{figure}

Figure~\ref{fig:chi1bin} gives the Gaussian rate-only baseline using the total selected yield in each channel. Over $20\leq m_a\leq100~\mathrm{GeV}$, the expected $95\%$ confidence-level upper limits on $|g_{t\bar t}|/f_a$ range from $0.32$ to $0.43~\mathrm{TeV}^{-1}$ in the hadronic channel and from $0.43$ to $0.57~\mathrm{TeV}^{-1}$ in the leptonic channel.

\begin{figure}[!htbp]
  \centering
  \subfloat[\label{fig:chi_hd}]{\includegraphics[width=.48\textwidth]{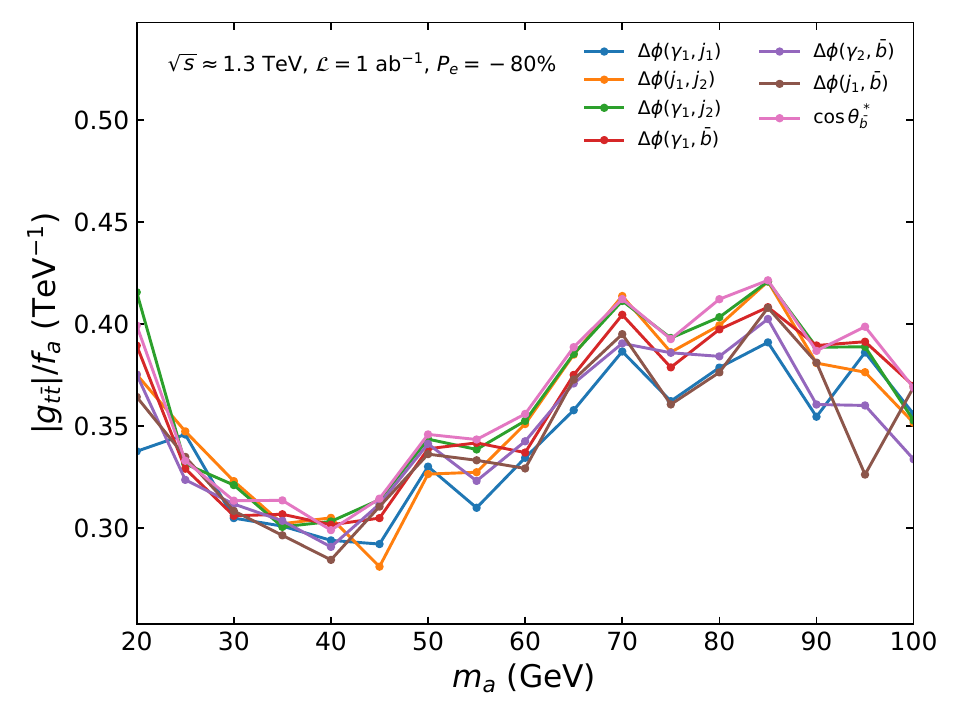}}\hspace{.015\textwidth}
  \subfloat[\label{fig:chi_lp}]{\includegraphics[width=.48\textwidth]{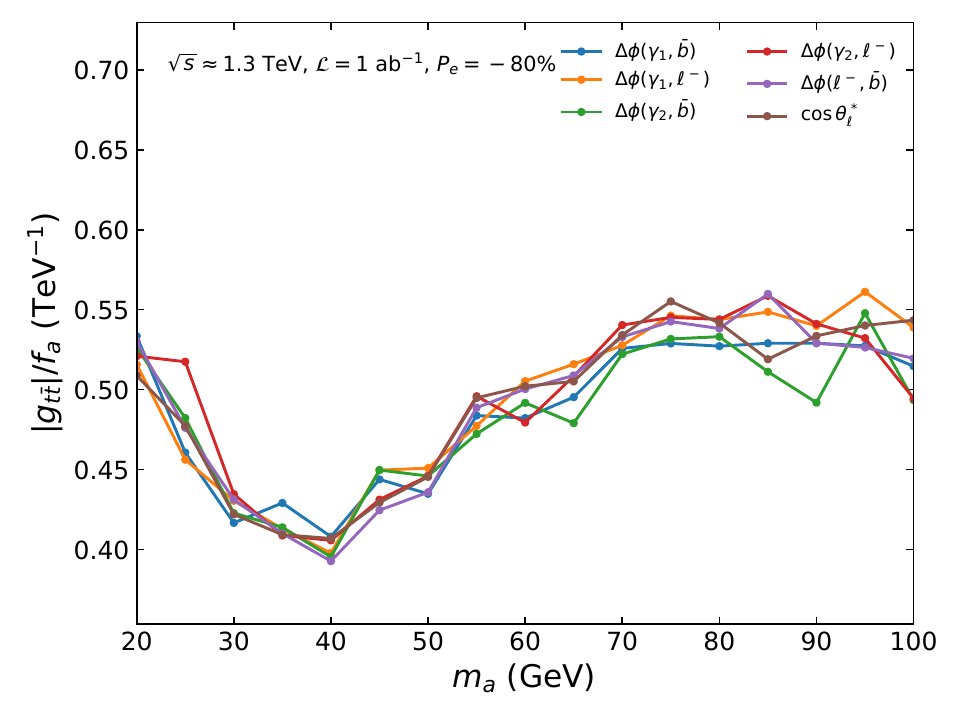}}
  \caption{Expected $95\%$ confidence-level upper limits on $|g_{t\bar t}|/f_a$ from the binned Gaussian analysis at $\mathcal{L}_{\mathrm{int}}=1~\mathrm{ab}^{-1}$. Each curve uses one angular observable in either (a) the hadronic or (b) the leptonic channel.}
  \label{fig:chi}
\end{figure}

Figure~\ref{fig:chi} shows the limits obtained by binning each angular observable separately after the full selection. The strongest individual limits range from $0.28$ to $0.39~\mathrm{TeV}^{-1}$ in the hadronic channel and from $0.39$ to $0.53~\mathrm{TeV}^{-1}$ in the leptonic channel. In the hadronic channel, $\Delta\phi(\gamma_1,j_1)$ and $\Delta\phi(j_1,j_b)$ generally give the strongest limits. The leptonic observables give limits within a few per cent of one another. The strongest binned limits improve on the rate-only baseline throughout the mass range.

The dashed curves in Fig.~\ref{fig:comparison} give the strongest individual Gaussian limit at each mass. The principal Poisson result uses one fixed observable per channel throughout the scan. The comparison therefore reflects both the choice of observable and the statistical treatment of the small background yields.

\end{document}